\documentclass[aps,prx,twocolumn,superscriptaddress,showpacs,amsmath,amssymb,longbibliography]{revtex4-2}
\usepackage[english]{babel}
\usepackage{amsmath}
\usepackage{bm}
\usepackage{dsfont}
\usepackage{graphicx,bbm} 
\usepackage[T1]{fontenc}
\usepackage{newtxtext,newtxmath}
\usepackage{epsfig} 
\usepackage{comment}
\usepackage{soul}
\usepackage[utf8]{inputenc}
\usepackage[colorlinks,linkcolor=blue,citecolor=blue,urlcolor=blue]{hyperref}
\usepackage{color}
\usepackage{latexsym}
\usepackage[normalem]{ulem}
\definecolor{nred} {RGB}{224,0,0}
\definecolor{nblue} {RGB}{28,130,185}
\definecolor{dgreen} {RGB}{78,138,21}
\definecolor{norange}{RGB}{230,120,20}

\begin{document} 

\title{Dynamical Symmetries: From Spin Chains to NMR Spectra of Molecules}
\author{Jakub Paw{\l}owski}
\affiliation{Wroc{\l}aw University of Science and Technology, Wroc{\l}aw, Poland}
\author{Nicolas Loizeau}
\affiliation{Niels Bohr Institute, University of Copenhagen, Copenhagen, Denmark}
\author{Marcin Mierzejewski}
\affiliation{Wroc{\l}aw University of Science and Technology, Wroc{\l}aw, Poland}
\author{Berislav Bu\v{c}a}
\altaffiliation{Deceased.}
\affiliation{Niels Bohr Institute, University of Copenhagen, Copenhagen, Denmark}
\affiliation{Universit\'{e} Paris-Saclay, CNRS, LPTMS, 91405, Orsay, France}
\affiliation{Clarendon Laboratory, University of Oxford, Parks Road, Oxford OX1 3PU, United Kingdom}
\affiliation{Universitat Aut\`{o}noma de Barcelona, 08193 Bellaterra, Spain}
\date{\today}
\begin{abstract}

Most numerical approaches to quantum dynamics   propagate in time either a state  or an observable. In this work, we adopt a different approach. We derive and implement a numerical algorithm for finding the operators that generate the dynamics, i.e.,  the dynamical symmetries of the Hamiltonian.  
Utilizing this concept, we then build a computational framework that  provides an accurate description of both short-time and infinite-time dynamics of local operators, in integrable as well as chaotic systems. Describing the dynamics in the regime of long but finite times is more challenging, as it requires dynamical symmetries with progressively increasing spatial support. To address this regime, we develop a numerical method that yields approximate results. We apply this approach to study quantum dynamics across a diverse range of problems, including integrable and chaotic one-dimensional spin chains, the two-dimensional transverse-field Ising model, and NMR spectra of complex molecules.
\end{abstract}
\maketitle

\section{Introduction}
Simulating the real-time dynamics of quantum many-body systems is one of the central problems of quantum theory. Depending on the underlying conservation laws and the structure of the Hamiltonian, quantum many-body systems exhibit a wide variety of dynamical phenomena. Generic chaotic systems thermalize: correlation functions of local observables decay to their equilibrium values, and no nontrivial dynamics survives at long times~\cite{DAlessio2016}. At the other end, integrable systems possess an extensive number of local (or quasilocal) conserved quantities that constrain their dynamics; their long-time behavior is well understood. The hardest and most interesting systems lie in between. These are systems that are neither integrable nor yet fully chaotic at accessible times or system sizes. In these systems, collective effects play a crucial role and the dynamics remains nontrivial at long times. Examples include hydrodynamics~\cite{Bertini2021,Stuart2024}, many-body localization~\cite{Nandkishore2015,Abanin2019, Sierant2025}, quantum many-body scars and the PXP model~\cite{Turner2018,Serbyn2021,Moudgalya2018, Chandran2023}, Hilbert-space fragmentation~\cite{Fragmentation1,fragmentationSanjay,SanjayReview}, time crystals~\cite{Wilczek2012,TCReview,Else2020,Mi2022}, and quantum synchronization~\cite{Buca2022Syn}. Such systems are typically hard to simulate classically.

State-of-the-art numerical approaches to quantum dynamics include tensor-network methods~\cite{Tindall2024, Begusic2024}, neural quantum states~\cite{Schmitt2020}, and, more recently, Pauli propagation~\cite{paulistrings1,Angrisani2025, Rudolph2026, BegusicChan2025}. These methods share a common strategy: they propagate a quantum object in time, either a state in the Schr\"odinger picture or an observable in the Heisenberg picture~\cite{Rakovszky2022, BegusicChan2025, Nandy2025}. The cost of such a propagation is set by the growth of entanglement or operator complexity.

In this work we take a different route. Instead of propagating a quantum object in time, we extract the operators that generate the dynamics: the dynamical symmetries of the Hamiltonian~\cite{Buca2020,Medenjak2020,Tindall2020,Buca2023}. Once these operators are known, the short- and long-time dynamics of many observables, which can be expanded in terms of them, follows directly, without solving the time evolution and without finite-size effects.
Crucially, the computationally demanding part of the calculation has to only be performed once and reused for all observables of interest.

The simplest way to illustrate the main scope of the present work is to consider a system of noninteracting particles described by the Hamiltonian
$H=\sum_n \epsilon_n a^{\dagger}_n a_n$. The simplicity of this model can be expressed in several equivalent ways. One way to see it is to note that, for the basic operators $Q=a_n$, $a^{\dagger}_n$, and $a^{\dagger}_n a_n$, the commutator with the Hamiltonian is proportional to the operator itself,
$[H,Q]=\omega_Q Q$. As a consequence, the time evolution of each of these operators involves a single frequency,
$Q(t)=\exp(i\omega_Q t)Q$. This property allows correlation functions constructed from these operators, or from their linear combinations, to be calculated straightforwardly.  

An analogous problem can be formulated for interacting many-body systems. Namely, one seeks operators that satisfy the commutation relation $[H,Q]=\omega_Q Q$ and such that physically relevant observables can be expressed as their linear combinations,
$A=\sum_Q c_Q Q$.
These properties allow the time dependence of $A$ to be obtained directly,
$A(t)=\sum_Q c_Q \exp(i\omega_Q t) Q$,
without any additional calculations. One distinguishes between operators $Q$ that correspond to $\omega_Q=0$ and those corresponding to $\omega_Q\ne0$. The former are integrals of motion, whereas the latter are referred to as dynamical symmetries \cite{Buca2019,Medenjak2020,Marko2,Tindall2020,Buca2020,Chinzei,Buca2023, Gunawardana2022}. Dynamical symmetries are closely related to the spectrum-generating algebras that underlie equally spaced towers of quantum many-body scars~\cite{Moudgalya2020SGA}.  

 An important requirement concerns the locality of $Q$. Nonlocal solutions of the equation $[H,Q]=\omega_Q Q$ can be readily constructed in terms of the eigenstates of the Hamiltonian, for example, as $Q=|E_n\rangle\langle E_m|$, where $H|E_n\rangle=E_n|E_n\rangle$. However, such operators are of little practical relevance, since their number scales as the square of the Hilbert-space dimension. Therefore, similarly to the case of integrals of motion \cite{Mierzejewski2015}, the relevant dynamical symmetries are those satisfying a locality (or quasilocality) condition~\cite{Tomaz_Prosen_1998,Doyon,Buca2023}, such that the observable $A$ can be accurately approximated as $A\simeq\sum_Q c_QQ$ using only a limited number of operators $Q$.
Locality is essential in the thermodynamic limit: the overlap $\langle Q | A\rangle$ between a (pseudo)local operator $Q$ and a local observable $A$ remains finite as the system size grows, whereas the overlap with an operator of the form $|E_n\rangle\langle E_m|$ vanishes with the dimension of the Hilbert space. Consequently, only (pseudo)local dynamical symmetries contribute to the dynamics of local observables in the thermodynamic limit, and these are the operators we aim to construct.

While the formal mathematical background for the dynamical symmetries has already been established in ~\cite{Buca2023,Doyon,Buca2020},
the identification of dynamical symmetries is, in general,  a complex problem. For integrals of motion and slowly relaxing operators, numerical constructions in a space of local operators already exist~\cite{Mierzejewski2015,Kim2015,Lin2017,Pawlowski2025,MoudgalyaMotrunich2023,MoudgalyaMotrunich2024,Craps2025}. 
Similar reasoning has also been applied to unitary quantum circuits \cite{Prosen2002,Znidaric2024,znidaric2024a,Znidaric2025}.
Local integrals of motion can also be extracted from a small number of eigenstates~\cite{Pawlowski2026} or reconstructed from data measured on a quantum processor~\cite{Shtanko2025}.  Simple, slowly evolving operators are also linked to the absence of thermalization~\cite{Yang2026}.

In this work, we derive and implement a numerical approach for approximating quasilocal dynamical symmetries in generic quantum spin systems with short-range interactions, both integrable and nonintegrable. The algorithm provides exact integrals of motion and local dynamical symmetries as well as their approximate forms in the quasilocal case. These operators allow the dynamics of physical observables to be captured accurately at short times as well as in the infinite-time limit, while providing a rough estimate of the dynamics at intermediate and long times. 

The commonly used numerical approaches rely on the propagation of quantum states, and the computational complexity of these methods is determined by the dimension of the Hilbert space. In contrast, the complexity of the approach presented in this work is not directly related to the geometric size of the system, but rather to the number of local operators required to construct the dynamical symmetries. Since the dimension of the operator space grows faster than that of the Hilbert space, Heisenberg-picture evolution is, in  general, computationally more expensive than the propagation of a quantum state. The same is therefore true for the present approach, except when one is interested in local dynamics of simple observables in very large systems with a complex geometry.

As a nontrivial example, we demonstrate that a numerical approach based on dynamical symmetries can be advantageous for studying NMR spectra of large molecules. In this case, it is not obvious how to partition the molecule into smaller subsystems that are compatible with the size limitations of state-propagation methods while avoiding artifacts introduced by the  partitioning. Existing classical approaches handle the exponential growth of the spin state space by restricting it adaptively~\cite{Kuprov2007} or by tensor-network compression~\cite{Savostyanov2014}, while the simulation of NMR experiments is also considered a promising application of quantum computers~\cite{Seetharam2023,Zhang2025NMR}. Interestingly, when applied to NMR spectra, the general method based on dynamical symmetries reduces to a method developed in quantum chemistry for simulating the NMR spectra of large molecules by evaluating the Liouvillian within a restricted set of density matrices \cite{Kuprov2007,Hogben2011}.

The paper is organized as follows. In Sec. II, we develop a general  method for identifying dynamical symmetries. In Sec. III, we show how to implement exact or approximate dynamical symmetries to calculate correlation functions of local observables. In Secs. IV and V, we apply this approach to the short- and long-time dynamics of integrable and chaotic spin chains. Sec. VI is devoted to the dynamics of the transverse-field Ising model, while Sec. VII focuses on NMR spectra of molecules. The last section contains a summary and a discussion of open problems.

\begin{figure}
    \centering
    \includegraphics[width=1.0\linewidth]{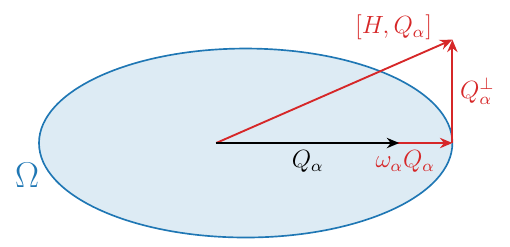}
    \caption{Schematic illustration of the idea behind our method for identifying dynamical symmetries. We consider a \emph{restricted} space of operators, $\Omega$, and determine a particular basis of $\Omega$. This basis contains local operators $Q_{\alpha}$ satisfying $[H,Q_{\alpha}] = \omega_{\alpha} Q_{\alpha}+ Q^{\perp}_{\alpha}$, where $Q^{\perp}_{\alpha}$ is orthogonal to all operators from $\Omega$. For $Q^{\perp}_{\alpha}=0$  the corresponding  $Q_{\alpha}$ is either an integral of motion when $\omega_{\alpha}=0$ or a dynamical symmetry when $\omega_{\alpha}\ne0$.}
    \label{sketch1}
\end{figure}

\section{Method for Identifying Local Integrals of Motion and Dynamical Symmetries}

The general idea underlying the construction of the dynamical symmetries is schematically illustrated in Fig.~\ref{sketch1}. We consider a system described by the Hamiltonian $H$ and introduce a restricted operator space $\Omega$. By solving a sequence of two eigenproblems (discussed later on), we determine a basis of $\Omega$ consisting of operators $Q_{\alpha}$ such that the commutator $[H,Q_{\alpha}]$ projected onto $\Omega$ is proportional to $Q_{\alpha}$. However, the commutator generally contains also a component, denoted by $Q_{\alpha}^{\perp}$, that lies outside $\Omega$. Systematically enlarging $\Omega$, we reduce $Q_{\alpha}^{\perp}$ and thus find more and more accurate approximations to the dynamical symmetries.  Below we discuss how this idea can be implemented in the spin models.  

The orthogonality of operators and their projections on $\Omega$ are understood through the Hilbert-Schmidt (HS) product 
\mbox{$\langle A  \mid B \rangle = {\rm Tr}(A^{\dagger}  B)/Z$}, where $Z$ is the dimension of the Hilbert space. We start with specifying the set of local operators, $A_i$, which forms the basis of $\Omega$. In the case of spin-$1/2$ models, it is natural to choose translationally invariant operators constructed from the products of spin operators: $ S^{z}_{\ell}$, $S^{+}_{\ell}= S^{x}_{\ell}+i S^{y}_{\ell}$,  $ S^{-}_{\ell}=  S^{x}_{\ell}-i S^{y}_{\ell}$,  and the identity, $ S^{0}_{\ell}$,
\begin{equation}
 A_{i}= a_i\sum_{\ell} 
S^{s_1}_{{\ell}} S^{s_2}_{{\ell}+1} ... S^{s_{M}}_{{\ell}+{M-1}}, \label{Ai}
\end{equation}
where the summation is carried over the lattice sites and \mbox{$s_{\ell}\in\{0,z,\pm\}$}. The index $i=1,\dots,N_O$ enumerates various  strings $i=(s_1,\dots,s_{M})$   and the constants $a_i$ are chosen such that $A_i$ are normalized, $\lVert A_i \rVert^2=\langle A_i\mid A_i\rangle=1$. By requiring that the first operator in Eq. \eqref{Ai} is not the identity, $S^{s_1}_{\ell} \ne S^{0}_{\ell}$, one obtains an orthonormal basis of $\Omega$, i.e., $\langle A_i  \mid A_j \rangle=\delta_{ij}$. 
  We systematically enlarge $\Omega$ by gradually increasing the  support $M$ in
 Eq.~\eqref{Ai}.

 To obtain the dynamical symmetries, we apply a unitary transformation and  introduce rotated operators, 
 \begin{equation}
Q_{\alpha}=\sum_i u_{i \alpha}  A_i\;.\label{trans0}  
 \end{equation}

 This transformation defines a new basis of $\Omega$, $\{ Q_{\alpha} \}$  with $\alpha=1,\dots,N_O$, which is also orthonormal, $\langle Q_{\alpha} \mid Q_{\alpha'} \rangle=\delta_{\alpha,\alpha'}$.
 The  transformation matrix, $u_{i \alpha}$, is set by a condition illustrated in Fig. \ref{sketch1}.
 Namely, we require that $[H,Q_{\alpha}]$ is orthogonal to all  basis operators other than $Q_{\alpha}$.
 Although each $Q_{\alpha}$ belongs to $\Omega$, the commutator $[H,Q_{\alpha}]$ does not need to. Consequently, one requires that 
 \begin{equation}
 [H,Q_{\alpha}]=\omega_{\alpha} Q_{\alpha}+Q^{\perp}_{\alpha},  \label{dynsym}
 \end{equation}
 where the condition $\langle Q_{\alpha'}|Q^{\perp}_{\alpha}\rangle=0$ holds for all indexes $\alpha$ and $\alpha'$. This orthogonality condition simply means that $Q^{\perp}_{\alpha}$ does not belong to $\Omega$, i.e., it does not have projections on any operator from $ \Omega$. Particularly important are the solutions of Eq. \eqref{dynsym} with $Q^{\perp}_{\alpha}=0$ for which one may explicitly write down their time-dependence, \mbox{$Q_{\alpha}(t)=\exp(i \omega_{\alpha}t) Q_{\alpha}$}. The latter holds both for the conserved operators when $\omega_{\alpha}=0$  and $Q_{\alpha}(t)={\rm const}$ and for the dynamical symmetries when $\omega_{\alpha}\ne 0$. Since $\Omega$ contains local operators one obtains either local integrals of motion (LIOMs) or local dynamical symmetries.

The requirement from Eq.~\eqref{dynsym} can be equivalently formulated as \mbox{$\langle Q_{\alpha'} \mid [H,Q_{\alpha}] \rangle= \delta_{\alpha',\alpha}\omega_{\alpha}$}. Using Eq.~\eqref{trans0}, the latter equation can be rewritten in terms of the original operators,
\begin{equation}
 \sum_{ij }u^{\dagger}_{\alpha' i} \langle A_i  \mid [H,A_j] \rangle  u_{j\alpha}= \delta_{\alpha',\alpha}\omega_{\alpha}. \label{eig0}   
\end{equation}
Consequently, the dynamical symmetries can be found via solving an eigenproblem for the Hermitian  matrix \mbox{${\cal L}_{ij}=\langle A_i  \mid [H,A_j] \rangle$}. The elements of the Liouvillian matrix,  ${\cal L}_{ij}$,  can be straightforwardly calculated
using the identities for the spin-1/2 operators, for example using  the software package described in Ref.~\cite{paulistrings1}. 

Taking Hermitian conjugation of Eq.~\eqref{dynsym}, one finds for Hermitian operators $Q^{\dagger}_{\alpha}=Q_{\alpha}$ that $\omega_{\alpha}=0$. Additionally, subspace with  $\omega_{\alpha}=0$ includes all local integrals of motion. These properties  demonstrate that the eigenproblem in Eq.~\eqref{eig0} may be highly degenerate. Consequently, each degenerate subspace (i.e., the subspace of $Q_{\alpha}$ with the same $\omega_{\alpha}$) can be further rotated in such a way that the rotation reveals modes with the smallest  $Q^{\perp}_{\alpha}$.  In other words, the aim of the first rotation from Eq.~\eqref{eig0} is to determine the frequencies $\omega_{\alpha}$, while the second rotation singles out approximate LIOMs ($\omega_{\alpha}=0$) and approximate dynamical symmetries 
($\omega_{\alpha}\ne 0$), cf. the sketch in Fig.~\ref{sketch1}. The smaller $\lVert Q^{\perp}_{\alpha} \rVert$, the 
better are the approximations. 

For brevity, we use the notation $\alpha \in \omega$ to label solutions of Eqs.~\eqref{trans0} and~\eqref{eig0},
$Q_{\alpha}$, from the degenerate subspace with the frequency $\omega_{\alpha}=\omega$.  
The second rotation introduces
$\tilde{Q}_{\beta}=\sum_{\alpha \in \omega} \tilde{u}_{\alpha 
\beta} Q_{\alpha}$ where the rotation matrix, $\tilde{u}_{\alpha 
\beta}$, is chosen in such a way that 
$\langle \tilde{Q}^{\perp}_{\beta} \mid
\tilde{Q}^{\perp}_{\beta'} \rangle=\delta_{\beta,
\beta'} \lambda_\beta$. This matrix can be obtained  via solving the following eigenproblem
\begin{equation}
\sum_{\alpha,\alpha' \in \omega}
\tilde{u}^{\dagger}_{\beta \alpha}
\tilde{m}_{\alpha\alpha'}
\tilde{u}_{\alpha' 
\beta'}=\delta_{\beta,
\beta'} \lambda_\beta \;, \label{eig1}
\end{equation}
where
\begin{equation}
 \tilde{m}_{\alpha\alpha'}=  \langle Q^{\perp}_{\alpha} \mid Q^{\perp}_{\alpha'} \rangle= \langle [H,Q_{\alpha}]-\omega Q_{\alpha} \mid 
[H,Q_{\alpha'}]-\omega Q_{\alpha'}\rangle   \;.
\end{equation}
 Since \mbox{$ \lVert \tilde{Q}^{\perp}_{\beta}  \lVert ^2=\lambda_{\beta}$},
the solutions of Eq. \eqref{eig1} with $\lambda_{\beta}=0$ give operators whose dynamics is fully contained within $\Omega$, i.e.,
$\tilde{Q}_{\beta}(t) \in \Omega$. For Hermitian operators, $A_i^\dagger=A_i$, and $\omega=0$, the eigenproblem in Eq. \eqref{eig1} is the same as in the algorithm discussed in Ref. \cite{Pawlowski2025} that amounts to singling out  static LIOMs.
Related constructions of slowly relaxing and quasiconserved operators of finite support were introduced in Refs.~\cite{Kim2015,Lin2017}.

For simplicity, we omit the tilde symbol from now on, \mbox{$\tilde{Q} \to Q$}. After solving the eigenproblems from Eqs.~\eqref{eig0} and  \eqref{eig1} we have the set of orthogonal operators $\{Q_{\alpha}\}$,  the corresponding set of frequencies $\{\omega_{\alpha}\}$ as well as information about the extent to which their dynamics are confined within $\Omega$. The latter information is encoded in $\{\lambda_{\alpha} \}$ which provide the squared norms, $ \lVert Q^{\perp}_{\alpha} \lVert^2 =\lambda_{\alpha}$.   

\section{Correlation functions of physical observables} 
\label{corfun}

LIOMs and the dynamical symmetries constructed in the preceding section are not merely mathematical artifacts of the studied model. In this section we demonstrate that they enable us to calculate the correlation functions of local operators without diagonalization of the Hamiltonian. We consider an observable $A\in \Omega$ and study the correlation functions \mbox{$c(t)=\langle A(t)|A\rangle$}. Since $\Omega$ is spanned by $\{Q_{\alpha}\}$, one may express  the observable as 
$A=\sum_{\alpha} \langle Q_{\alpha}|A \rangle Q_{\alpha} $ and write the correlation function in the form
\begin{equation}
c(t)=\sum_{\alpha} \langle A(t)|Q_{\alpha}\rangle
\langle Q_{\alpha}| A\rangle=
\sum_{\alpha} \langle A|Q_{\alpha}(-t)\rangle
\langle Q_{\alpha}| A\rangle\;. \label{dyn}
\end{equation}

The definition of the dynamical symmetries allows one to obtain the time evolution of $Q_{\alpha}(t)$ through a Taylor expansion. In particular, the $n$-th  time-derivative of $Q_{\alpha}(t)$  at time $t=0$ can be calculated from Eq.~\eqref{dynsym}
\begin{equation}
Q^{(n)}_{\alpha}(0)=
 (i \omega_{\alpha})^n Q_{\alpha} +(i)^n
\sum_{k=0}^{n-1}\omega_{\alpha}^{n-1-k} \; {\cal L}^k Q^{\perp}_{\alpha}\; ,
\label{taylor}
\end{equation}
where we introduced the Liouvillian ${\cal L} Q^{\perp}_{\alpha}=[H,Q^{\perp}_{\alpha}]$, along with the notation
\begin{equation}
{\cal L}^k Q^{\perp}_{\alpha} =\underbrace{[H,[H,[H,\dots,[H,Q^{\perp}_{\alpha}]\dots]]]}_{k\ \text{times}}\; ,
\end{equation}
and  ${\cal L}^0 Q^{\perp}_{\alpha}=Q^{\perp}_{\alpha}$. This yields the Taylor expansion of the studied correlation function where we separately consider two contributions
$c(t)=c_{\infty}(t)+\delta c(t) $.  The former one,
$c_{\infty}(t)$, originates from modes with $\lambda_{\alpha}= 0$ whose dynamics are confined within $\Omega$, and the latter contribution, $\delta c(t)$, originates from the remaining modes with $\lambda_{\alpha}\ne 0$. Using Eq.~\eqref{taylor} one finds
\begin{eqnarray}
c_{\infty}(t) &=& \sum_{\alpha : \lambda_{\alpha}=0}
e^{-i \omega_{\alpha} t} |\langle Q_{\alpha}|
A\rangle|^2, \label{cinxf} \\ 
\delta c(t) &=& \sum_{\alpha : \lambda_{\alpha}\ne 0}
e^{-i \omega_{\alpha} t} |\langle Q_{\alpha}|
A\rangle|^2  \nonumber \\
&+&
\sum_{\alpha : \lambda_{\alpha}\ne 0}
\sum_{n=2}^{\infty}\frac{(-it)^n}{n!}
\sum_{k=1}^{n-1} \omega^{n-k-1}_{\alpha} \langle Q_{\alpha}| A\rangle\langle A | {\cal L}^k Q^{\perp}_{\alpha}  \rangle \nonumber\; . \label{cperp} \\
\end{eqnarray}
The first contribution, $c_{\infty}(t)$, is exact at any time $t$. In particular,  it accurately determines the long-time correlation function, which originates from LIOMs and dynamical symmetries contained in $\Omega$. However, the set $\{Q_{\alpha}\}$  does not span $\Omega$ when it is restricted to operators with $\lambda_{\alpha}=0$. Consequently, $c_{\infty}(0)<c(0)$, unless $A$ is taken as a linear combination of LIOMs and exact dynamical symmetries. Therefore, to correctly describe the short-time dynamics of an arbitrary operator, one needs to include the other contribution $\delta c(t)$. The latter contribution cannot be exactly calculated at longer times because of the term $\langle A | {\cal L}^k   Q^{\perp}_{\alpha}  \rangle$ in Eq.~\eqref{cperp}. The operators $Q^{\perp}_{\alpha}$ do not belong to $\Omega$ and are not  systematically taken into account. One needs to apply some approximation.  

In the subsequent section, we  develop two general approximations for $\delta c(t)$.
The first approximation is accurate at short times but does not capture the long-time dynamics.
This amounts to neglecting the contributions to $\delta c(t)$ involving operators that do not belong to $\Omega$. In other words, we neglect the second line in Eq.~\eqref{cperp}, which contains ${\cal L}^k Q^{\perp}_{\alpha}$.
The second approach is less accurate in the short-time regime but does not introduce significant
 artifacts at long times and correctly captures the infinite-time regime.
Altogether, the dynamics based on the dynamical symmetries provides accurate results for short- and infinite-time regimes and approximate results for long but finite times.

\section{Short-time dynamics}
\subsection{Simple dynamical symmetries}

As a basic test of our method, we consider a model that hosts both local integrals of motion and local or quasilocal dynamical symmetries. To this end, we study the XXZ model with a magnetic field, $h$, along the $z$-direction,
\begin{equation}
    H_{1}(h) = \frac{J}{2} \sum_{\ell} \left(S^+_{\ell}S^-_{\ell+1} + \mathrm{h.c.}\right) +  \Delta \sum_{\ell} S^z_{\ell} S^z_{\ell+1} + h \sum_{\ell} S^z_{\ell}\;.\label{hamh2}
\end{equation}
We set $J=1$ and consider two values of the anisotropy parameter, $\Delta=1$ and $\Delta=-1/2$. In the former case, the global SU(2) symmetry is broken only by the magnetic field, such that $S^x_{\rm tot}=\sum_{\ell}S^x_{\ell}$ and $S^y_{\rm tot}=\sum_{\ell}S^y_{\ell}$ commute with $H_1(h=0)$. Using this observation, one can then readily identify two strictly local dynamical symmetries,
\begin{equation}
Q_{1,\pm}(t)=\exp(\pm iht) \sum_{\ell}S^{\pm}_{\ell}\;. \label{exactdynsym}
\end{equation}
The second case with $\Delta=-1/2$ is known to support quasilocal dynamical symmetries which are considerably more difficult to identify~\cite{Medenjak2020}.

\begin{figure}
    \centering
    \includegraphics[width=1.0\linewidth]{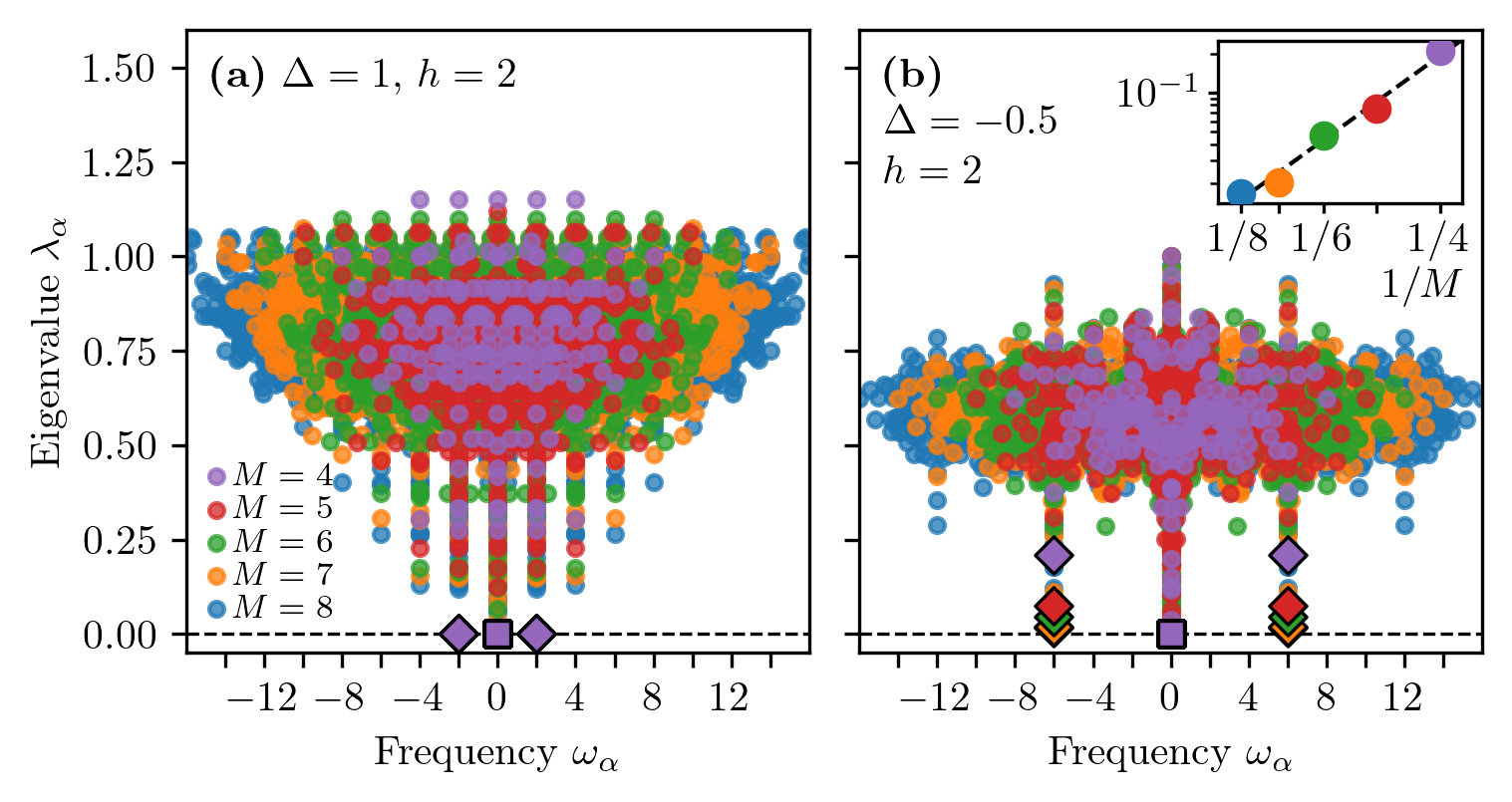}
    \caption{The set of $Q_{\alpha}$ obtained for the XXZ model with field $h=2$. Each $Q_{\alpha
    }$ is represented by the frequency $\omega_{\alpha}$ and $\lambda_{\alpha}$ obtained from Eqs.~\eqref{eig0} and~\eqref{eig1}, respectively. Results for $\Delta=1.0$ and $\Delta=-\frac{1}{2}$ are shown in (a) and (b), respectively. In the former case there are two local dynamical symmetries from Eq.~\eqref{exactdynsym} visible as modes with $\omega_{1,\pm}=\pm h$
    and $\lambda_{1,\pm}=0$.    The inset in (b) shows $\lambda_{2,\pm}$ for quasilocal dynamical symmetries, $Q_{2,\pm}$, with $\omega_{2,\pm}=\pm 3h$.
    }
    \label{fig:modes}
\end{figure}

Figure~\ref{fig:modes}(a) shows the solutions of the eigenproblems from Eqs.~\eqref{eig0} and~\eqref{eig1} for $\Delta=1$ and various supports $M$, with the latter introduced in Eq.~\eqref{Ai}.
There are multiple modes $Q_{\alpha}$ with $\omega_{\alpha}=0$ and $\lambda_{\alpha}=0$ which represent integrals of motion
contained in $\Omega$. One observes also two local dynamical symmetries from Eq.~\eqref{exactdynsym} corresponding to  $\omega_{1,2}=\pm 2$ and $\lambda_{1,2}=0$. 

The second case with $\Delta=-1/2$, shown in Fig. ~\ref{fig:modes}(b), also hosts local integrals of motion. However, dynamical symmetries $Q_{2,\pm}$ with frequencies $\omega_{2,\pm}=\pm 3h$ are quasilocal. Consequently, the corresponding $\lambda_{2,\pm}$ are nonzero for any finite support, $M$,  but they vanish when $M\to \infty$, as shown in the inset in Fig. ~\ref{fig:modes}(b).  

\begin{figure}
    \centering
    \includegraphics[width=\linewidth]{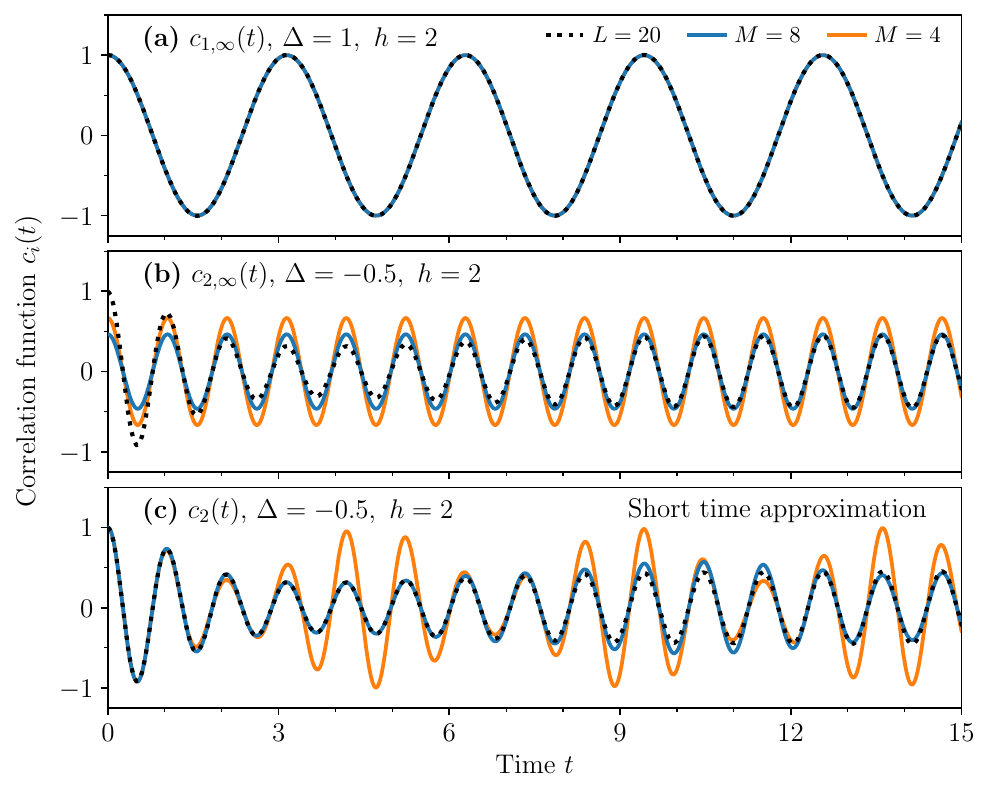}
   \caption{Correlation functions in a chain described by the Hamiltonian~\eqref{hamh2}, with magnetic field $h=2$ and various values of $M$. (a) $c_{1,\infty}(t)$, defined in Eq.~\eqref{cinxf}, for $\Delta=1$ and the operator given in Eq.~\eqref{oper1}. (b), (c) Results for $\Delta=-1/2$ and the operator given in Eq.~\eqref{oper2}: (b) $c_{2,\infty}(t)$ obtained from the quasilocal dynamical symmetry shown in Fig.~\ref{fig:modes}; (c) $c_2(t)$ in the short-time approximation, i.e., neglecting the last term in Eq.~\eqref{cperp}.}
    \label{fig:dynamics}
\end{figure}

 Next, we investigate to what extent the dynamical symmetries capture the dynamics of other operators. To this end, we calculate the correlation function \mbox{$c_i(t)=\langle O_i(t)|O_i\rangle$} and compare the results obtained using the dynamical symmetries with those obtained using the standard Lanczos propagation method~\cite{Park1986}. For the latter, we consider a system of $L=20$ sites and study the dynamics in the full Hilbert space. For completeness, we first consider the case $\Delta=1$, for which we choose the trivial operator
\begin{equation}
    O_1 = a_1\sum_{\ell} S^+_{\ell} + \mathrm{h.c.}\;, \label{oper1}
\end{equation}
where the prefactor $a_1$ is set by the normalization condition $\lVert O_1 \rVert=1$.
Figure~\ref{fig:dynamics}(a) confirms that $c_{1,\infty}(t)$ from Eq.~\eqref{cinxf} reproduces the exact dynamics. The summation in Eq.~\eqref{cinxf} can be restricted to the two modes $Q_{1,\pm}$, since the considered operator, $O_1$, has no projection on any other $Q_{\alpha}$.

As a nontrivial example, we study the case with $\Delta=-1/2$ where we examine the correlation function for the operator 
\begin{equation}
    O_2 = a_2 \sum_{\ell} S^+_{\ell} S^+_{\ell+1} S^+_{\ell+2} + \mathrm{h.c.}\label{oper2}
\end{equation}
Figure~\ref{fig:dynamics}(b) shows $c_{2,\infty}(t)$ from Eq.~\eqref{cinxf}, where the summation is carried out over the two quasilocal modes $Q_{2,\pm}$ discussed above. The latter modes are taken from the numerical calculations presented in Fig.~\ref{fig:modes}. 
In  agreement with the analytical arguments presented in Sec.~\ref{corfun}, the modes with vanishingly small $\lambda_{\alpha}$ reproduce the long-time dynamics but are insufficient to capture the short-time decay of the correlation function, because they do not span $\Omega$. Since $Q_{2,\pm}$ are quasilocal, increasing $M$ yields increasingly accurate modes in the numerical calculations.

Finally, in Fig.~\ref{fig:dynamics}(c), we show the analogous correlation function, $c_2(t)=c_{2,\infty}(t)+\delta c_2(t)$, obtained within the short-time approximation, i.e., we take all $Q_{\alpha}$ and neglect the last term in Eq.~\eqref{cperp}. Within this approximation, one indeed accurately reproduces the short-time dynamics. However, including modes with substantial $\lambda_{\alpha}$ introduces artifacts at longer times. These artifacts become smaller as the support $M$ is increased.

To summarize this subsection, we note that there are two strategies, depending on whether one is interested in the short-time or long-time regime. In the former case, one includes all modes $Q_{\alpha}$, regardless of whether their dynamics are confined to the space of operators $\Omega$. In the latter case, one includes only the modes with the smallest $\lambda_{\alpha}$, whose dynamics remain well confined within $\Omega$. In Sec.~\ref{ltd} we propose an approximate phenomenological approach that smoothly connects both regimes.

\ \\
\subsection{Generic, nonintegrable spin chain}

\begin{figure}
    \centering
    \includegraphics[width=\linewidth]{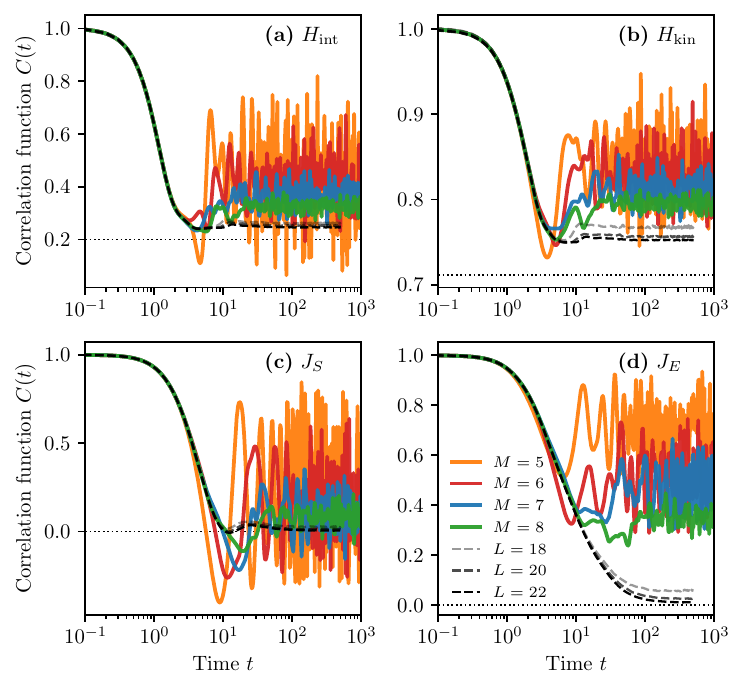}
    \caption{Dynamics of generic correlation functions in the strongly perturbed XXZ model with $\Delta_2=0.5$, in the short-time approximation. Panels (a)-(d) show correlation functions calculated for operators from
    Eqs.~\eqref{op1}-\eqref{op4}, as indicated in the plots. Dotted horizontal lines show the exact asymptotic values of the correlation functions. The curves labeled as $L=18,20,22$ show the results from the Lanczos propagation method applied in the full Hilbert space.
   }
    \label{fig:undamped_corr_fun}
\end{figure}

The method discussed in this work is not restricted to integrable systems but can also be applied to generic spin models. In this subsection, we demonstrate its performance for a spin chain in which integrability is broken by next-nearest-neighbor interactions. We consider the following Hamiltonian  
\begin{equation}
    H_{2} = \frac{J}{2} \sum_{\ell} \left(S^+_{\ell}S^-_{\ell+1} + \mathrm{h.c.}\right) +  \Delta \sum_{\ell} S^z_{\ell} S^z_{\ell+1} + \Delta_2 \sum_{\ell} S^z_{\ell} S^z_{\ell+2}\;,
\end{equation}
with $\Delta=0.75$ and a substantial $\Delta_2=0.5$ so that the studied system is far away from the integrable regime.
In what follows we study the correlation functions, $c(t)$, in the short-time approximation obtained for the following operators. 
\begin{eqnarray}
H_\mathrm{int}  &=& a_\mathrm{int} \sum_{\ell} S^z_{\ell}S^z_{\ell+1} \;, \label{op1}\\
H_\mathrm{kin} & = & a_\mathrm{kin} \sum_{\ell} \tfrac12(S^+_{\ell}S^-_{\ell+1}+\mathrm{h.c.})\;,\\ 
J_S&=& a_S  \sum_{\ell} i(S^+_{\ell}S^-_{\ell+1}-\mathrm{h.c.}) \;,\\
J_E&=& a_E\sum_{\ell}  i\big( S^-_{\ell}S^z_{\ell+1}S^+_{\ell+2}+\Delta S^z_{\ell}S^+_{\ell+1}S^-_{\ell+2}  \nonumber \\
&& + \Delta  S^+_{\ell}S^-_{\ell+1}S^z_{\ell+2}-\mathrm{h.c.}\big)\;.\label{op4}
\end{eqnarray}
The prefactors $a_\mathrm{int},\dots, a_E$ are fixed by the normalization condition. The motivation for choosing these operators is as follows: the first two operators have nonzero projections on the Hamiltonian, and  their corresponding correlation functions remain nonzero in the infinite-time limit, even when integrability is broken. Hence, the asymptotic values of these correlation functions provide benchmarks for the long-time dynamics. These values can be determined analytically for an infinite system and these exact analytic predictions are indicated by dotted lines in Fig.~\ref{fig:undamped_corr_fun}.
The third operator is the spin current, while the fourth is the energy current of the integrable system, i.e., for $\Delta_2=0$.

The resulting correlation functions are shown in Fig.~\ref{fig:undamped_corr_fun}, together with results obtained using the Lanczos propagation method for finite systems with $L=18,20,22$. One observes that the applied approximation accurately captures the short-time dynamics. Moreover, increasing the support $M$ extends the time window over which the approximation remains accurate. However, when all modes $Q_{\alpha}$ are retained regardless of their $\lambda_{\alpha}$ values, errors at longer times appear unavoidable for any finite $M$. Nevertheless, the resulting long-time artifacts become less pronounced as the support $M$ increases. A phenomenological solution to this problem is discussed in the subsequent section.

\section{Approximate long-time dynamics}
\label{ltd}
In this section, we discuss a scheme that accounts for the fact that the time evolution of $Q_{\alpha}$ with $\lambda_{\alpha} \ne 0$ inevitably causes $Q_{\alpha}(t)$ to leak outside of $\Omega$, with this leakage being captured by $Q^{\perp}_{\alpha}$, see Fig. \ref{sketch1}. Conceptually, our approximation consists in assuming that this leakage occurs in one direction only. Specifically, we replace the contributions from $Q^{\perp}_{\alpha}(t)$ by an exponential damping of the modes, $Q_{\alpha}$. Below, we establish a phenomenological relation between the damping rate and the norm $\lVert Q^{\perp}_{\alpha} \rVert$.

We consider a general system that does not contain relevant dynamical symmetries with large frequencies $\omega_{\alpha}$ and \mbox{$\lambda_{\alpha} \ne 0$}.  One observes from the second term in Eq.~\eqref{cperp} that higher-order corrections 
rapidly grow with high powers of $\omega_{\alpha}$. Therefore, we introduce a cutoff, $|\omega_{\alpha}|<\omega_c$, for $Q_{\alpha}$ that occur in Eq.~\eqref{cperp}  and contribute to $\delta c(t)$. The remaining $Q_{\alpha}$ clearly do not span $\Omega$, and hence the cutoff introduces errors already at short times.

We inspect the lowest-order contribution to $\delta c(t)$ originating from $Q^{\perp}_{\alpha}$, namely, the second term in Eq.~\eqref{cperp} for $n=2$.
\begin{eqnarray}
\delta c_{\perp}(t)&\simeq&\frac{-t^2}{2}\sum_{\alpha} {}^{'}
\langle Q_{\alpha}| A\rangle\langle A | [H,Q^{\perp}_{\alpha}]  \rangle \nonumber \\
&=&\frac{-t^2}{2}\sum_{\alpha} {}^{'}
\langle Q_{\alpha}| A\rangle\langle [H,A] | Q^{\perp}_{\alpha}  \rangle \nonumber\\
&=&\frac{-t^2}{2}\sum_{\alpha,\alpha'} {}^{'}
\langle Q_{\alpha}| A\rangle \langle A |Q_{\alpha'} \rangle
\langle [H,Q_{\alpha'}]
 | Q^{\perp}_{\alpha}  \rangle \nonumber\\
 &\simeq&\frac{-t^2}{2}\sum_{\alpha,\alpha'} {}^{'}
 \langle A |Q_{\alpha'} \rangle
\langle Q^{\perp}_{\alpha'}
 | Q^{\perp}_{\alpha}  \rangle \langle Q_{\alpha}| A\rangle, 
 \label{cpap1}
\end{eqnarray}
where $\sum_{\alpha}^{'}$ denotes summation over $\alpha$ such that $\lambda_{\alpha}\ne 0$ and $|\omega_{\alpha}|<\omega_c$.
Consequently, the magnitude of the contribution $\delta c_{\perp}(t)$ is quantified (to lowest order in $t$) by the matrix $\langle Q^{\perp}_{\alpha'}  | Q^{\perp}_{\alpha}  \rangle$. Then it is convenient to introduce another unitary transformation of operators which makes this matrix diagonal. We define 
\begin{equation}
q_n =\sum_{\alpha}{}^{'}v_{\alpha n} Q_{\alpha},\quad \quad
q^{\perp}_n=\sum_{\alpha}{}^{'}v_{\alpha n} Q^{\perp}_{\alpha} \label{trans1} 
\end{equation}
where the transformation matrix is determined by 
\begin{equation}
\langle q^{\perp}_n |q^{\perp}_{n'} \rangle=
\sum_{\alpha,\alpha'}{}^{'} v^{\dagger}_{n \alpha'}
\langle Q^{\perp}_{\alpha'}
 | Q^{\perp}_{\alpha} \rangle v_{\alpha n'}=\delta_{n,n'}
 \mu_n, \label{eig2}.
\end{equation}
While the above eigenproblem appears similar to that in Eq.~\eqref{eig1}, the latter is solved separately within degenerate subspaces corresponding to a fixed frequency $\omega_{\alpha}$. Here, we instead aim to diagonalize the matrix $\langle Q^{\perp}_{\alpha'}|Q^{\perp}_{\alpha}\rangle$ constructed from all considered modes satisfying $|\omega_{\alpha}|<\omega_c$.

Expressing $\delta c_{\perp}(t)$ from Eq.~\eqref{cpap1} in terms of the rotated modes, one obtains the following simple expression:
\begin{equation} 
\delta c_{\perp}(t)=\frac{-1}{2} \sum_n t^2 \mu_n \;
|\langle A|q_n\rangle|^2 \;.\label{cpap2}
\end{equation}
One observes that the magnitude of $\delta c_{\perp}(t)$ that accounts for the leakage of operators beyond $\Omega$ depends on time as $\sim \sqrt{\mu_n} t$. Our approximation amounts to replacing the second term in Eq.~\eqref{cperp} by a phenomenological damping, $q_n\to q_n\exp(-t\sqrt{\mu_n})$, introduced into the first term. One ends up with
\begin{equation}
\delta c(t) = \sum_{\alpha}{}^{'} 
\sum_{n,n'}
e^{\left(-i \omega_{\alpha} -\sqrt{\mu_n}  -\sqrt{\mu_{n'}}\right) t} 
v^{\dagger}_{n'\alpha} v_{\alpha n}
\langle A|q_{n'}\rangle \langle q_n|A\rangle \;
\label{cpar1},
\end{equation}
where the modes ($q_n$) and damping rates  ($\sqrt{\mu_n}$) are defined in Eqs.~\eqref{trans1} and ~\eqref{eig2}, respectively.

\begin{figure}
    \centering
    \includegraphics[width=\linewidth]{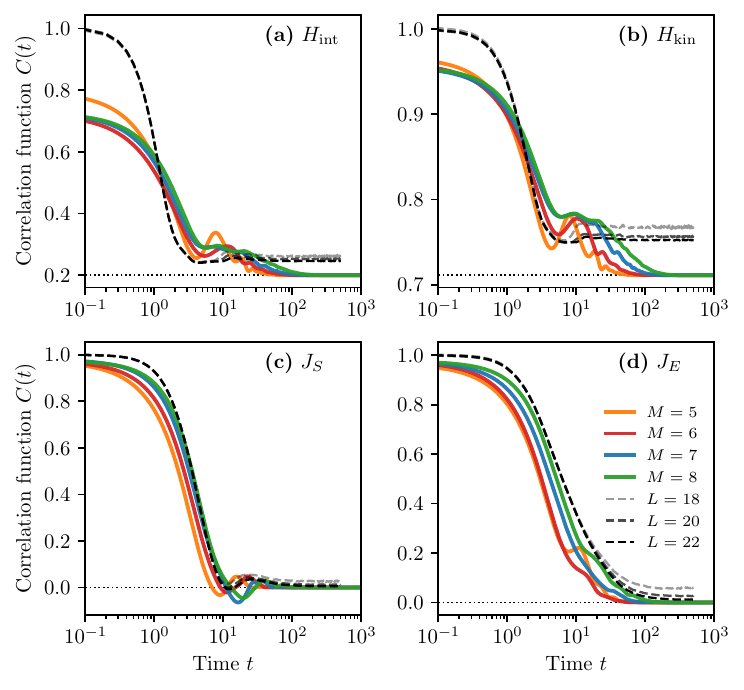}
    \caption{The same as in Fig.~\ref{fig:undamped_corr_fun} but in a long-time approximation, see  Eq.~\eqref{cpar1}  with the cut-off frequency $|\omega_{\alpha}|<\omega_c$ and $\omega_c=1$. Dotted horizontal lines show the exact asymptotic values of the correlation functions. 
   }
    \label{fig:damped_corr_fun}
\end{figure}

In summary, the approximation amounts to expressing the correlation functions $c(t)=c_{\infty}(t)+\delta c(t)$ as a sum of an exact contribution coming from  local integrals of motion and dynamical symmetries contained in $\Omega$, see Eq.~\eqref{cinxf}, and an approximate damped contribution from other modes, see
Eq.~\eqref{cpar1}. The damping rates $\sqrt{\mu_{n}}$ as well as the transformation matrix, $v_{\alpha n}$, are obtained from solving the additional eigenproblem from Eq.~\eqref{eig2}.
Although the damping is introduced phenomenologically, it involves a single free parameter, namely the cut-off frequency $\omega_c$.

Figure~\ref{fig:damped_corr_fun} shows the same correlation functions as in Fig.~\ref{fig:undamped_corr_fun}, but obtained from Eq.~\eqref{cpar1} with the cut-off frequency $\omega_c=1$. This cut-off eliminates certain modes $Q_{\alpha}$, so that the remaining operators no longer span $\Omega$. Consequently, the correlation functions at $t=0$ are smaller than unity. The impact of this simplification depends on the operator. The resulting error is quite substantial for $H_{\rm int}$, shown in Fig.~\ref{fig:damped_corr_fun}(a), but relatively insignificant for other operators. Most importantly, the long-time approximation accurately reproduces the infinite-time results. This is because the artifacts which in the short-time approximation emerge from nonzero $\lambda_{\alpha}$, are now suppressed by the exponential damping. We also observe that this phenomenological damping captures the relaxation times reasonably well.

\section{Two-dimensional transverse-field Ising model}

\begin{figure*}
    \centering
    \includegraphics[width=1.0\linewidth]{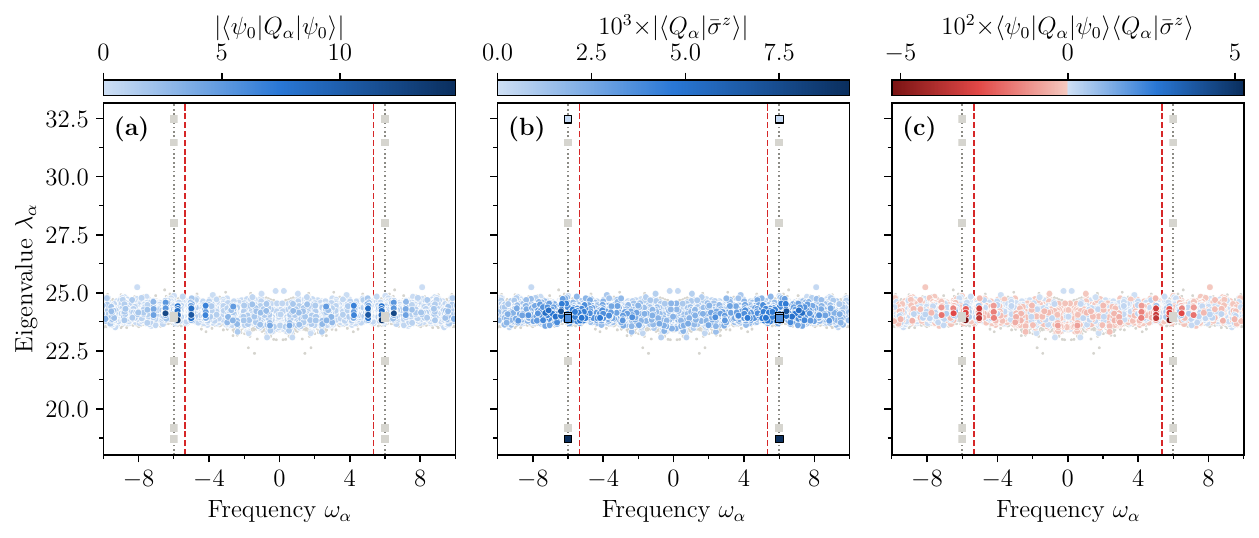}
\caption{Modes $Q_\alpha$ obtained for the basis operators defined in Eq.~\eqref{Ai2D} at the transverse field $h_x=3$. Modes are placed by frequency $\omega_\alpha$ and $\lambda_\alpha$. Colors show various contributions to the magnetization $m(t)$ from Eq.~\eqref{2ddyn}:
(a) $|\langle\psi_0|Q_\alpha|\psi_0\rangle|$, (b) $|\langle Q_\alpha|\bar{\sigma}_z \rangle|$ and
(c) $A_\alpha=\langle\psi_0|Q_\alpha|\psi_0\rangle\langle Q_\alpha|\bar{\sigma}_z\rangle$.
Grey points are below $10^{-8}$ times the maximum in each panel. Dotted lines mark the  Rabi frequency  $|\omega_\alpha|=2h_x$. Dashed vertical lines mark the dominant frequency obtained from the Fourier transform of MPS results  in Fig.~6(c1) from Ref.~\cite{Vovrosh_2026}.}
    \label{fig:tfim2d_modes}
\end{figure*}

\begin{figure}
    \centering
    \includegraphics[width=1\linewidth]{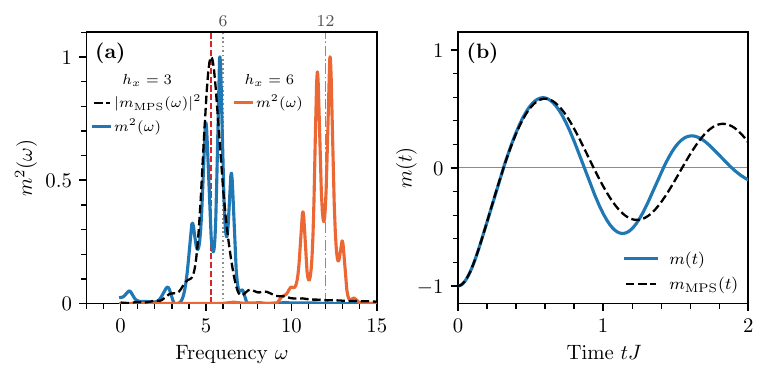}
\caption{(a) Squared magnitude of the Fourier transform of $m(t)$ obtained from the dynamical symmetries, 
Eq.~\eqref{2dfourier}, compared with that of the Fourier transform of MPS results, $m_{\rm MPS}(t)$, discussed in Fig.~6(c1) in Ref. \cite{Vovrosh_2026}.
The MPS data are available only over a short time window, and the corresponding Fourier transform is obtained using the simplest estimate given in Eq.~\eqref{FTMPS}.
All power spectra in panel (a) are individually normalized so that the maximum of each power spectrum is unity.
(b)  $m(t)$ and $m_{\rm MPS}(t)$ in the time domain.
Dashed and dotted vertical lines are the same as in Fig.~\ref{fig:tfim2d_modes}. 
}
\label{fig:tfim2d_dynamics_spectrum}
\end{figure}

In this section, we consider a problem that is notoriously challenging for all known numerical methods, namely the dynamics of two-dimensional spin systems. Specifically, we study the transverse-field Ising model on a $L \times L$ square lattice
with open boundaries,
\begin{equation}
 H=J \sum_{\langle \ell,\ell'\rangle}\sigma_{\ell}^z\sigma_{\ell'}^z
   +h_x\sum_{\ell}\sigma_{\ell}^x\;,\label{ham2d}
\end{equation}
where each nearest-neighbor bond, $\langle \ell,\ell'\rangle$, is counted once, and we set $J=1$. The dynamics of this seemingly simple model has recently been used as a benchmark for the state-of-the-art numerical methods~\cite{Vovrosh_2026}, with special emphasis on the tensor-network methods based on  one-dimensional matrix product states (MPS), tree tensor networks (TTN) and two-dimensional tensor networks (2D-TN). For the stronger field, $h_{x}=3$,
the dynamics beyond time $t \simeq 2$ appears very challenging and discrepancies between various methods  increase with the system size.  

Here, we follow exactly the same protocol as in Ref.~\cite{Vovrosh_2026}. This includes using Pauli matrices in the definition of the Hamiltonian
and the studied observable, contrary to the rest of the manuscript, which exclusively uses spin-$1/2$ operators.
The only change we make is swapping the boundary conditions for periodic ones, which is necessary for our method to work in the thermodynamic limit. We  
start from a fully polarized product state, \mbox{$|\psi_0\rangle=|\downarrow\rangle^{\otimes L}$}, and compute the expectation value 
\begin{equation}
 m(t)=\langle\psi_0|e^{iHt} \sigma_\ell^z e^{-iHt}|\psi_0\rangle=\frac{1}{L}\sum_{\ell=1}^{L} \langle\psi_0| \sigma_\ell^z(t)|\psi_0\rangle\;.
 \label{eq:quench}
\end{equation}
We use the fact that both the initial state and the Hamiltonian are invariant under lattice translations so that the expectation values of $\sigma_\ell^z$ are independent of $\ell$. 
In the case of a two-dimensional system, one needs to modify the definition of the operators from Eq.~\eqref{Ai} which span $\Omega$, 
\begin{equation}
 A_i = a_i\sum_{\ell} \prod_{\ell'\in (3 \times 3)} \sigma^{s(i,\ell')}_{\ell+\ell'} \label{Ai2D}\;,
\end{equation}  
where $(3 \times 3)$ denotes a square, $3\times3$ plaquette centered  at site $\ell=0$. The spin flip ($\sigma^{z,y}\to -\sigma^{z,y}$, $\sigma^{x}\to  \sigma^{x}$) does not change the Hamiltonian and we consider only those $A^i$ which are odd under this transformation, since they are the only ones relevant for the dynamics  of $\sigma^z_\ell$ in Eq.~\eqref{eq:quench}.
Apart from these modifications, we follow the same procedure as described in the preceding sections for spin chains. Solving the eigenproblems from Eqs.~\eqref{eig0} and~\eqref{eig1} we obtain a set of modes $Q_{\alpha}$ along with frequencies $\omega_{\alpha}$ and $\lambda_{\alpha}$. To compare our methods with the results reported in Ref.~\cite{Vovrosh_2026}, which cover the time window $0\le t\le 3$, we employ the short-time approximation. Then, one finds the expectation value 
\begin{equation}
 m(t)=\sum_\alpha e^{i\omega_\alpha t} \langle\psi_0|Q_\alpha|\psi_0\rangle 
 \langle Q_\alpha | \bar{\sigma}_z \rangle,\quad \bar{\sigma}_z= \frac{1}{L}\sum_{\ell=1}^{L}\sigma_\ell^z\;. \label{2ddyn}
\end{equation}
We  note that the matrix elements of operators, e.g., $ \langle\psi_0|Q_\alpha|\psi_0\rangle$, should not be confused with the HS products of operators, $\langle Q_\alpha | \bar{\sigma}_z \rangle$.  

In what follows, we compare our results with those obtained using tensor-network methods, for which an initial product state $|\psi_0\rangle$ without entanglement is particularly favorable. In contrast, the complexity of our approach lies 
in identifying the modes $Q_{\alpha}$. Once these modes have been determined, the time-dependent expectation values such as those in Eq.~\eqref{2ddyn} can be calculated for various operators and for an arbitrary translationally-invariant initial state, $|\psi_0\rangle$. Thus, the problem considered here constitutes a challenging benchmark for our approach: it combines an initial state that is particularly well suited to tensor-network methods with the additional overhead of identifying these modes $Q_{\alpha}$ in our approach that do not contribute to $m(t)$. 

Fig.~\ref{fig:tfim2d_modes} shows the modes $Q_{\alpha}$ represented by the corresponding frequencies, $\omega_{\alpha}$ and $\lambda_{\alpha}$. All panels show the same set of modes while the coloring explains their contribution to $m(t)$ as described by successive factors in Eq.~\eqref{2ddyn}. In particular, colors
in panels (a), (b) and (c) show $|\langle\psi_0|Q_\alpha|\psi_0\rangle|$,  $|\langle Q_\alpha | \bar{\sigma}_z \rangle|$ and $\langle\psi_0|Q_\alpha|\psi_0\rangle \langle Q_\alpha | \bar{\sigma}_z \rangle$, respectively. Vertical dashed lines show the dominant frequency obtained  from the Fourier transform of results  in Fig.~6(c1) from Ref.~\cite{Vovrosh_2026}.  One observes an almost uniformly spread spectrum of frequencies
indicating that relevant modes are selected by the  choice of the initial state and the studied observable. In particular, one may inspect the most stable modes, i.e., modes with the smallest $\lambda_{\alpha}$,  at the Rabi frequency $\pm 2 h_x$. They have a large projection on the studied operator $\bar{\sigma}_z$, see Fig.~\ref{fig:tfim2d_modes}(b), but a vanishing expectation value in the initial state, see Fig.~\ref{fig:tfim2d_modes}(a).
Thus, although they are important for the dynamics of the studied operator, $\bar{\sigma}_z$,  they do not contribute to the dynamics that starts from the particular $|\psi_0 \rangle$ that was considered in Ref.~\cite{Vovrosh_2026}.

The modes which are relevant for the present problem are marked by dark colors in Fig.~\ref{fig:tfim2d_modes}(c). In order to present their relevance in a quantitative way, we have calculated the Fourier transform of Eq.~\eqref{2ddyn}
\begin{equation}
m(\omega)=\sum_\alpha \delta(\omega-\omega_{\alpha}) \langle\psi_0|Q_\alpha|\psi_0\rangle 
 \langle Q_\alpha | \bar{\sigma}_z \rangle, \label{2dfourier}
\end{equation}
where the $\delta$ function has been artificially broadened into a Lorentzian,
\begin{equation}
    \delta(\omega - \omega_\alpha) \longrightarrow \frac{1}{\pi}\frac{\Gamma}{(\omega-\omega_\alpha)^2 + \Gamma^2},
\end{equation}
with half-width at half-maximum $\Gamma=0.3$.
Results based on dynamical symmetries are compared with the Fourier transform of MPS results from Ref. \cite{Vovrosh_2026},
\begin{equation}
    m_{\rm MPS}(\omega) = \frac{1}{2\pi} \int_0^T m_{\rm MPS}(t) \, e^{-i \omega t} \, {\rm d}t, \label{FTMPS}
\end{equation}
with $T=2\pi$ determined by the longest available time in the reference data.
This comparison is shown in  Fig.~\ref{fig:tfim2d_dynamics_spectrum}(a). In contrast to MPS, in our approach we observe a multiple-peak structure with a strong peak at the Rabi frequency and another slightly below the dominant MPS peak. As $h_x$ increases, the oscillations at the Rabi frequency must become increasingly pronounced. 
To demonstrate that our method correctly captures this feature, Fig.~\ref{fig:tfim2d_dynamics_spectrum}(a) also shows results for a field twice as strong, i.e., $h_x=6$, for which the  peaks closest to the Rabi frequency exhibit an increased weight. 

Finally, in Fig.~\ref{fig:tfim2d_dynamics_spectrum}(b), we compare the results of our method, Eq.~\eqref{2ddyn}, with the MPS data in the time domain. Although the quantitative differences become substantial at longer times, our approach still captures the main features of the MPS results.  The problem considered is well suited to MPS methods, but represents a near worst-case benchmark for our approach. In particular, we do not observe any robust dynamical symmetries associated with small $\lambda_{\alpha}$, indicating that all operators evolve relatively rapidly beyond the considered space, $\Omega$. Neither the initial state nor the considered observable  singles out a dominant mode. Nevertheless, the approach based on the dynamical symmetries provides a reasonable estimate of the short-time dynamics. In the following section, we discuss a problem that is well suited to our method.

\begin{figure*}[htbp]
    \centering
    \includegraphics[width=1.0\linewidth]{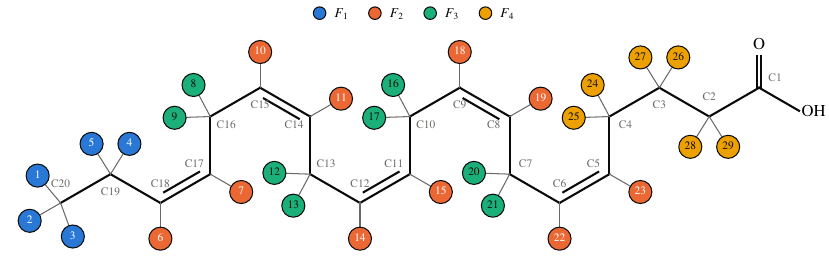}
    \caption{Structure of the EPA molecule, showing proton-spin assignment ($1\dots 29$), carbon atoms ($C1\dots C20$), bonds, and the division of the molecule into groups ($F_1,\dots,F_4$).}
    \label{fig:EPA}
\end{figure*}

\section{Application to NMR spectra of molecules}

Nuclear magnetic resonance (NMR) spectroscopy measures the dynamics of the nuclear spins of a molecule. The spectrum depends on the chemical structure, and this is what makes NMR a standard tool for identifying molecules~\cite{Levitt2008}. To identify an unknown sample, one measures its spectrum and looks it up in a database that links spectra to molecules~\cite{Dashti2018}. Building such a database requires the reverse operation: for each candidate molecule, one computes its spectrum. This is a quantum simulation problem. It is easy for small molecules, but for large molecules it requires advanced simulation methods~\cite{Hogben2011,Seetharam2023}. The simulation proceeds in two steps. First, the molecule is mapped onto a spin system. Each NMR-active hydrogen nucleus   becomes a spin-$1/2$, and the chemical environment and the bonds determine the parameters of a spin Hamiltonian. For liquid-state NMR, this Hamiltonian is
\begin{equation}
    H_{\rm NMR} = \sum_i \nu_i S^z_i + \sum_{i<j} J_{ij}\, \vec{S}_i \cdot \vec{S}_j ,
    \label{eq:hnmr}
\end{equation}
where $\nu_i$ are the chemical shifts and $J_{ij}$ are the spin-spin couplings between nuclei. In this section, we label the lattice sites by indices \(i,j\).

Second, one computes the spin dynamics generated by the Hamiltonian~\eqref{eq:hnmr}. The measured signal, the free induction decay, is the total magnetization as a function of time. In the high-temperature limit relevant to NMR, it is the autocorrelation function
\begin{equation}
    c(t) = \langle A(t) | A \rangle, \qquad A = \sum_i S^x_i ,
    \label{eq:fid}
\end{equation}
where the Hilbert--Schmidt product is the one defined in Sec.~II. The spectrum is the Fourier transform of $c(t)$. It consists of a set of peaks whose positions and intensities encode the chemical shifts and couplings.

Equation~\eqref{eq:fid} is exactly the type of correlation function studied in Sec.~\ref{corfun}. Expanding $A$ in dynamical symmetries, $A=\sum_{\alpha} \langle Q_{\alpha}|A \rangle Q_{\alpha} $ gives the spectrum directly as a set of lines at the frequencies, $\omega_{\alpha}$, with weights $|\langle Q_{\alpha}|A\rangle|^2$. No time evolution generated by $H_{\rm NMR}$ is needed. Modes with $\lambda_{\alpha}\ne 0$ are not exact and contribute to the broadening of spectral lines (equivalently, to decay in the time domain), as discussed in Sec.~\ref{ltd}. In this section, rather than using $\lambda_{\alpha}$ to determine the broadening, we fit the widths of the spectral lines to the experimental data.

As a concrete example, we consider eicosapentaenoic acid (EPA)~\footnote{Also known as (5\textit{Z},8\textit{Z},11\textit{Z},14\textit{Z},17\textit{Z})-Icosa-5,8,11,14,17-pentaenoic acid.} (an omega-3 fatty acid) containing 29 nuclear spins~\footnote{The hydrogen atom in the carboxyl group is not counted because it does not couple to other spins.}. 
In the framework discussed in the preceding sections, we obtain a spin model defined on a graph with 29 nodes, as schematically shown in Fig.~\ref{fig:EPA}. 
The motivation for this choice is to study a molecule for which obtaining NMR spectra is technically nontrivial, while also allowing us to benchmark our method against other simulated spectra. Specifically, we compare the results obtained using dynamical symmetries with those from the GISSMO database~\cite{Dashti2017,Dashti2018,GISSMO_EPA}. We also use experimental results for EPA that are provided in GISSMO. 

Since GISSMO relies on exact diagonalization to create the spin models by fitting them to the experimental spectrum, an approximation was used, in which the molecule was divided into four groups $F_1,F_2,F_3,F_4$ containing $5, 10, 8$ and $6$ spins respectively. The four groups in the GISSMO model are chosen according to the chemical environments of the protons associated with carbon atoms, see Fig.~\ref{fig:EPA} and a more detailed discussion in Appendix~\ref{app:spin_mat}.
\begin{figure}[htbp]
    \centering
    \includegraphics[width=0.7\linewidth]{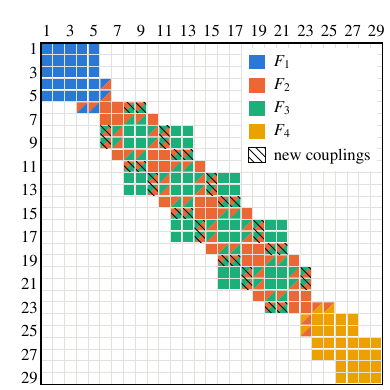}
    \caption{Nonzero elements of the spin matrix, $J_{ij}$, of the EPA molecule. Colors correspond to different groups, as discussed in the main text and shown in Fig.~\ref{fig:EPA}. Split cells correspond to couplings between groups, which are treated perturbatively within the GISSMO approach while in our approach they are treated within a full secular approximation. Hatched cells correspond to additional couplings we introduced in our refined model. For detailed chemical discussion, see the Appendix \ref{app:spin_mat}.}
    \label{fig:spin_matrix}
\end{figure}
On the level of the spin Hamiltonian, this grouping is consistent with the condition that, for spins $i$ and $j$ belonging to different groups, we have $|J_{ij}|/|\nu_i - \nu_j| \ll 1$. The grouping of the relevant spins in the EPA molecule, labeled $1\dots 29$, is illustrated using distinct colors in Fig.~\ref{fig:EPA} while the nonzero spin couplings, $J_{ij}$, are schematically shown in Fig. \ref{fig:spin_matrix}.
Such a grouping allows one to use the so-called secular approximation. This amounts to neglecting the Hamiltonian terms $\propto S^+_i S^-_j + S^-_i S^+_j$ that couple spins belonging to different groups, while retaining the $S^z_i S^z_j$ terms. However, since the exact diagonalization of the blocks cannot capture any coupling between them, within GISSMO the latter  terms are also omitted at the level of diagonalization and reintroduced phenomenologically as first-order splittings of the peaks in the NMR spectra. 

The main advantage of our method is that 
for fixed operator support $M$, the computational complexity  grows only polynomially with the number of spins. It allows us to incorporate interactions throughout the molecular spin system, without partitioning the Hamiltonian into independently simulated fragments.
However, it is convenient (although not essential) to retain the well-justified secular approximation. Specifically, for interactions between different groups, we retain only the Hamiltonian terms $\propto S^z_i S^z_j$.
Then, the resulting Hamiltonian conserves the total magnetization separately in each group, $S_{F_k}^z = \sum_{i\in F_k} S_i^z$ for $k=1,\dots,4$. Like most other conservation laws, the conservation of $S_{F_k}^z$ allows us to decompose the operator space $\Omega$ into disconnected (orthogonal) subspaces $\Omega_{(p1,p2,p3,p4)}$ that remain disconnected under the time evolution. Consequently, the search for dynamical symmetries can be carried out independently in each subspace. Since we are interested in the dynamics of only a single operator $A$ defined in Eq.~\eqref{eq:fid}, it is sufficient, for our purposes, to perform calculations only in the subspace containing it. The above conservation laws substantially reduce the number of basis operators and allow us to study systems with larger supports, $M$.
Details of the decomposition of $\Omega$ into subspaces are discussed in the Appendix~\ref{app:op_basis}.

\begin{figure*}
    \centering
    \includegraphics[width=1.0\linewidth]{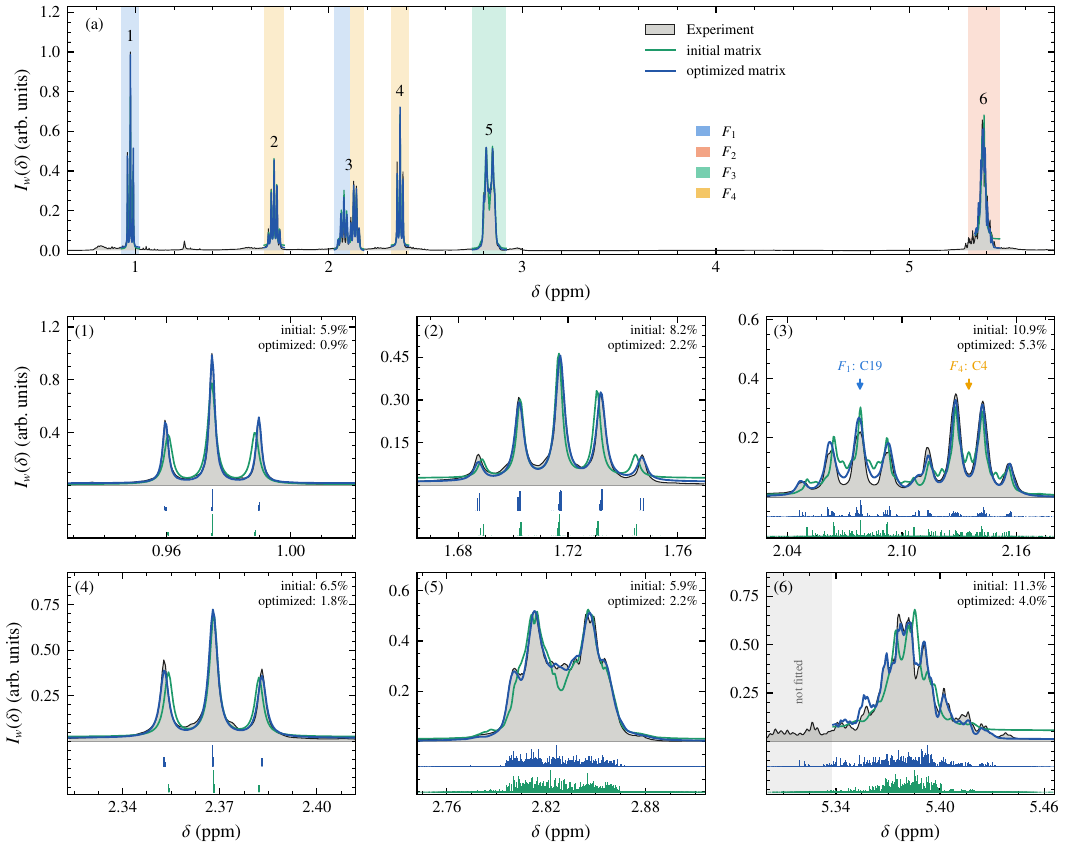}
    \caption{Experimental and calculated NMR spectra of the EPA molecule. The experimental spectrum is shown by the grey fill and black outline. The simulated spectra with the initial and optimized spin matrices are shown in green and blue, respectively. In both cases we used the space of operators with support on up to $M=8$ sites. Panel (a) shows the full spectrum while panels (1)–(6) resolve the marked peak windows. Window shading in (a) identifies the contributing groups $F_k$. For window (3), two groups contribute, $F_1$ and $F_4$, as marked with arrows on panel (3). Narrow lines at the bottom of panels (1)-(6) indicate individual frequencies of the dynamical symmetries.  Weights of the latter are independently rescaled within each window for visibility. Percentages give the root-mean-square (RMS) deviations 
  defined as the square roots of the cost function from Eq.~\eqref{cost1}.
  The shaded region in panel (6) is excluded from fitting.}
    \label{fig:old_spectrum}
\end{figure*}

\begin{figure*}
    \centering
    \includegraphics[width=1.0\linewidth]{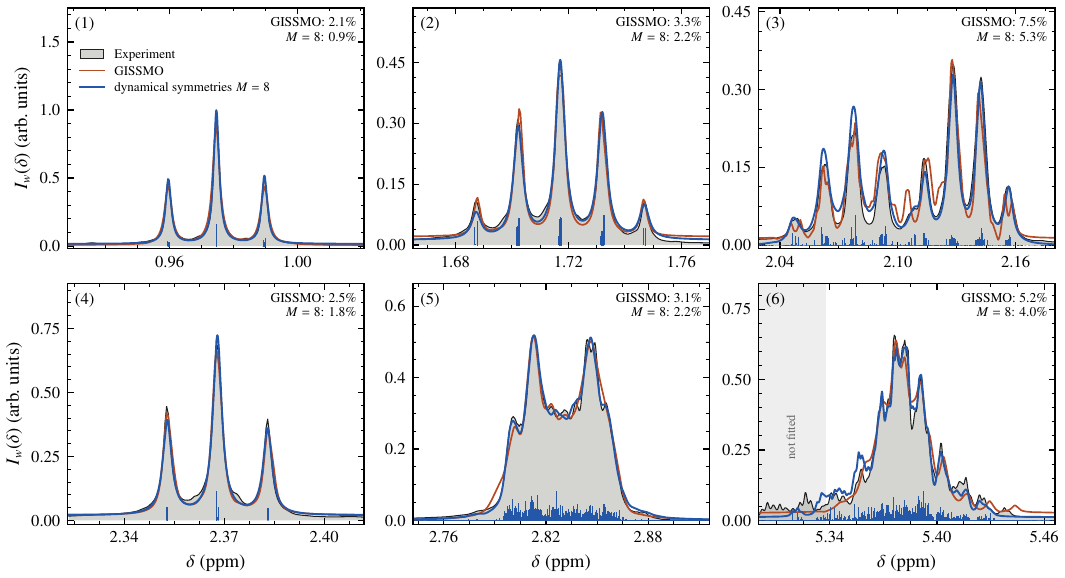}
    \caption{The same as in Fig. \ref{fig:old_spectrum} but the results from the methods based on dynamical symmetries are compared with the results from GISSMO.  
}
    \label{fig:new_spectrum}
\end{figure*}

First, we estimate the coupling constants, $J_{ij}$, in Eq.~\eqref{eq:hnmr},  based on the chemical literature and the shifts, $\nu_i$, from the experimental spectrum itself. The details are discussed in the Appendix \ref{app:spin_mat}. In the following, we refer to this set of model parameters as the initial spin matrix, $J^{\mathrm{ini}}_{ij}$. Fig. \ref{fig:old_spectrum}(a) shows the full NMR spectrum in which one observes six distinct frequency windows, which we enumerate by the index $w=1,\dots, 6$. These distinct windows arise primarily from six groups of different chemical shifts, $\nu_i$.  We calculate the Fourier transform of the correlation function from Eq.~\eqref{eq:fid} separately in each window
\begin{equation}
    I_{w,\lambda_w,\boldsymbol{\theta}}(\omega) = \mathrm{Re} \int_0^\infty  e^{-\lambda_w t} e^{  i \omega t}  \langle A(t)|A\rangle \, \mathrm{d}t\;.
    \label{eq:intensity}
\end{equation}
In particular, for each window we use a single decay parameter $\lambda_w$. It replaces all $\lambda_{\alpha}$  and introduces a single Lorentzian broadening for the spectral peaks in this window.
For convenience, we retain explicit dependence of the Fourier transform on model parameters stored in a vector $\boldsymbol{\theta}=\left(\nu_1,\dots,J_{12},\dots \right)$. It encodes all the chemical shifts and the spin-spin couplings from the Hamiltonian~\eqref{eq:hnmr}.  

To quantify the agreement between the predicted and experimental spectra, $I_{w,{\rm exp}}(\omega)$, we define the cost function within each frequency window
\begin{multline}
\mathcal{C}_{w,\lambda_w,\boldsymbol{\theta}}= \\
\frac{\min_{s_w,b_w}
\Big\langle\left[s_w I_{w,\lambda_w,\boldsymbol{\theta}}(\omega) +b_w- I_{w,{\rm exp}}(\omega)\right]^2\Big\rangle_{\omega}}{\max_{\omega} \left[ I_{w,{\rm exp}}(\omega) \right]^2} \label{cost1}
\;,
\end{multline}
where $\langle \dots \rangle_{\omega}$ denotes averaging over frequencies for which the experimental data are available in GISSMO.  The parameters $s_w$ and $b_w$ account for the overall intensity scale and baseline offset, respectively, and are independently assigned to each frequency window. These parameters enter the predicted intensities linearly. Their optimal values can therefore be determined by linear least squares for each choice of widths $\lambda_w$ and the model parameters, $\boldsymbol{\theta}$.

Figure \ref{fig:old_spectrum} shows a comparison of experimental data with our approach. Panels (1)-(6) show data for the frequency windows $w_1-w_6$. Here, we used the initial spin matrix and optimized only the spectral broadenings via minimization of the cost function from Eq.~\eqref{cost1} with respect to a single parameter $\lambda_w$ per window. While our results for the initial  spin matrix correctly reproduce the main features of the experimental spectra, there are also clear differences in the fine structure of the peaks. Moreover, the GISSMO results 
in figure \ref{fig:new_spectrum} show better agreement with the experimental data and yield smaller errors, displayed in the plots as square roots of the cost function from Eq.~\eqref{cost1}. This can be attributed to the fact that the GISSMO spin matrix  is optimized to reproduce the experimental data while we used just guessed values of the model parameters.  Since GISSMO  accounts only approximately for the couplings between different blocks $F_1,\dots,F_4$,  the GISSMO spin matrix compensates for errors inherent in the GISSMO method. Applying this spin matrix within our approach would unavoidably introduce artifacts because it would compensate for errors that do not arise in our method.

\begin{figure}
    \centering
    \includegraphics[width=0.75\linewidth]{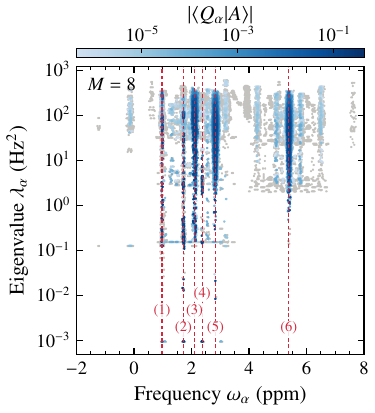}
\caption{Modes $Q_{\alpha}$ obtained from full diagonalization of the $M=8$ eigenproblem with the optimized spin matrix, corresponding to narrow blue lines from the spectra in Fig.~\ref{fig:new_spectrum}. Points are colored according to the overlap with the target mode $A$ from Eq.~\eqref{eq:fid}. Dashed red lines connect groups of modes with parts of the NMR spectrum marked in Fig. \ref{fig:old_spectrum}(a). To maintain the convention of the NMR spectroscopy, the frequencies are expressed in the same units as the chemical shifts (see Appendix~\ref{app:spin_mat}).}
    \label{fig:nmr_modes}
\end{figure}

For the above reason, we have also optimized the spin Hamiltonian to ensure that our approach well reproduces the details of the experimental NMR spectrum. The details of the optimization procedure are described in the Appendix~\ref{app:opt} and below we only summarize the main differences with respect to the GISSMO method. Our treatment of the full secular Hamiltonian makes it possible to replace  $16$ independent couplings between sectors $F_2$ and $F_3$ with just a {\it single} parameter, shown as split red-green cells in Fig.~\ref{fig:spin_matrix}. 
Unlike in the original GISSMO parametrization, these couplings no longer need to compensate for the separate diagonalization of individual fragments. Additionally, we introduce another class of couplings between the $F_2$ and $F_3$ groups, also captured by a {\it single} parameter (hatched cells in Fig.~\ref{fig:spin_matrix}). To stabilize the high-dimensional nonlinear optimization, we also incorporate a simple quadratic penalty term for the couplings. This term accounts for chemically plausible values and ranges of these parameters, $J_{ij}\sim J^{\mathrm{ini}}_{ij}\pm \sigma_{ij} $. Specifically, we use the cost function
\begin{equation}
\mathcal{C}_{\boldsymbol{\lambda},\boldsymbol{\theta}} =\sum_{w=1}^6\mathcal{C}_{w,\lambda_w,\boldsymbol{\theta}}+
\Lambda \sum_{ij}\frac{(J_{ij}-J^{\mathrm{ini}}_{ij})^2}{\sigma^2_{ij}}\;,
\label{optim_glob}
\end{equation}
 where $\boldsymbol{\lambda}=(\lambda_1,\dots,\lambda_6)$ and the last term allows for a modest tuning of parameters whose precise values are not known. The summation in the penalty term runs only over pairs $(i,j)$ with distinct couplings, i.e., spin pairs sharing the same coupling are counted only once. The penalty strength is set to $\Lambda=0.0001$. 
 Explicit forms of both the initial spin matrix, $J^{\mathrm{ini}}_{ij}$, and the optimized one, $J_{ij}$, as well as the discussion of the initial conditions and the penalty terms, are provided in Appendix~\ref{app:spin_mat}.

Figure~\ref{fig:old_spectrum} shows the NMR spectrum obtained from our method with the optimized spin matrix, compared with the experimental data as well as with the results for the initial (guessed) spin matrix. In figure~\ref{fig:new_spectrum} we compare  our results with those obtained from the GISSMO method. 
One observes that the present method reproduces very well all the details of the experimental spectrum and does not introduce any spurious peaks. We also note that for all frequency windows, our method has smaller errors than GISSMO, whereby the errors are quantified by the square root of the cost function from Eq.\eqref{cost1}. Finally, the optimized values of the couplings remain consistent with the general expectations from the chemical literature, contrary to certain GISSMO values, see Table~\ref{tab:couplings} for details. It suggests that the latter artifacts in the GISSMO method may originate from the decoupling of the full Hamiltonian into disconnected spin groups. Such artifacts do not emerge in our method that is based on the dynamical symmetries.    

To connect with the results of the previous section, in Fig.~\ref{fig:nmr_modes} we show all modes (from the symmetry sector containing $A$)  obtained for the optimized $M=8$ spin matrix, together with their projections on the target observable $A$. Dark colors indicate the dynamical symmetries that are relevant to the NMR spectra, some of which have extremely small $\lambda_{\alpha}$, signaling almost undamped oscillations. One also observes multiple other modes with very distinct frequencies. Although they are not visible in the NMR spectra, they are relevant to the dynamics of other observables in the studied spin model.

It is important to emphasize that our method is not the only approach that allows one to estimate NMR spectra of large molecules without diagonalizing the Hamiltonian. The key feature of our method is that it relies on the matrix elements of the Liouvillian within a restricted space of observables. An alternative approach, discussed in the chemical literature, is based on the matrix elements of the Liouvillian within a restricted set of density matrices \cite{Kuprov2007,Hogben2011}. The numerical complexity of the two methods is similar, and both are subject to the same limitation: it is not obvious how to handle cases in which the restricted subspace is not invariant under the action of the Liouvillian. In our approach, however, we have a diagnostic criterion that allows us to assess the quality of this approximation. Specifically, one should minimize \(\lambda_{\alpha}\), thereby constructing slowly decaying integrals of motion and slowly decaying dynamical symmetries.

\section{Discussion and conclusions}

We have introduced a numerical method that constructs approximate dynamical symmetries of spin systems in a space $\Omega$ of local operators. The method solves two eigenproblems. The first one gives the frequencies of the modes. The second one gives, for each mode, a measure $\lambda_{\alpha}$ of how much of its dynamics leaks out of $\Omega$. Local integrals of motion and dynamical symmetries come out of the same calculation, as modes with zero and nonzero frequency. For lattice models the calculation is done directly in the thermodynamic limit, and the only control parameter is the support $M$ of the operators.

The modes are computed once and then give the dynamics of any observable in $\Omega$, for any translationally invariant initial state. The modes with $\lambda_{\alpha}=0$ contribute exactly at all times and fix the infinite-time value of the correlation functions. For the remaining modes we used two approximations. The short-time approximation keeps all modes and neglects their leakage out of $\Omega$. It is accurate over a time window that grows with $M$. The long-time approximation keeps the modes below a cutoff frequency and damps them. It loses accuracy at short times and gives the correct infinite-time value. 

We have shown that this approach works well for one-dimensional spin chains. As a kind of worst-case benchmark, we have also tested our method by calculating the dynamics of a two-dimensional transverse-field Ising model starting from a fully polarized product state. Although our method cannot outperform MPS-based methods, which are optimal for this problem, the approach based on dynamical symmetries provides a reasonable estimate of the short-time dynamics.  

In contrast, our method is well suited to computing NMR spectra of molecules. The spectrum is the list of the mode frequencies with their weights on the total magnetization, so the dynamical symmetries are the spectral lines. At fixed $M$, the size of the operator basis grows linearly with the number of spins. This let us treat the 29 spins of the EPA molecule at once, without splitting it into groups as GISSMO does. The resulting spectrum is closer to experiment than the GISSMO one, with fewer parameters.

In Ref.~\cite{loizeau2025}, we constructed dynamical symmetries in Krylov space. That construction works in an infinite system, so the frequencies are complex, and the imaginary part is the decay rate of the mode. Here the operator space is finite and all frequencies are real. The decay of a mode shows up as leakage out of $\Omega$, measured by $\lambda_{\alpha}$. We do not know yet how to connect these complex frequencies to $\lambda_{\alpha}$. This connection would replace the phenomenological damping by a derived decay rate.

The long-term goal of numerical NMR is to compute spectra from first principles, starting from the molecular structure alone. This takes two steps. The first step goes from the molecule to the spin system, i.e., to the chemical shifts and couplings. It is an electronic-structure problem, usually solved with density functional theory. The second step goes from the spin system to the spectrum. Our method covers this step without fragmenting the molecule. In this work the spin system was still fitted to the experimental spectrum. If the first step is accurate enough, the combination would predict the spectra of large molecules without fitted parameters.

Several other questions are open. All our results use the infinite-temperature Hilbert-Schmidt product, and the extension to finite temperature remains to be done. The method does not handle pseudolocal dynamical symmetries that are not quasilocal. Natural applications are systems where long-lived modes are expected: quantum many-body scars, Hilbert-space fragmentation, meson-like excitations, and time crystals. The method could also be extended to Floquet dynamics and to open systems.

\begin{acknowledgments}
We acknowledge fruitful discussions with Rafał Kowalczyk concerning the chemical aspects of the spin matrix used to calculate NMR spectra.  J.~P. and M.~M. acknowledge support from the National Science Centre (NCN), Poland via project 2025/59/B/ST3/00029.
N.L. and B.B. were supported by a research grant (42085) from Villum Fonden.
B.B. was supported by the French National Research Agency (ANR) under project ANR-24-CPJ1-0150-01.
The EmPhasys project has received funding from the European Research Council (ERC) under the European Union's HORIZON ERC programme (Grant agreement No.~101231537).
We acknowledge the use of Claude Code, primarily with Opus 5.5, for writing code used in the 2D TFIM and NMR sections of the manuscript. Additionally, the initial chemical analysis of our NMR results was assisted by Opus 5.5. We have verified all model outputs and take full responsibility for the presented results.

\end{acknowledgments}

\appendix

\begin{figure*}
    \centering
    \includegraphics[width=1.0\linewidth]{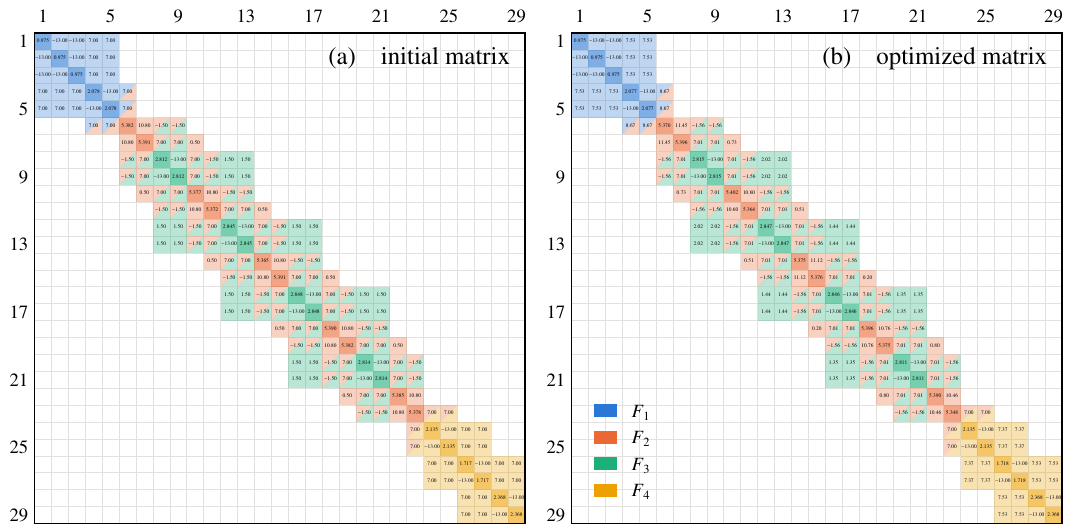}
    \caption{(a) Initial spin matrix of EPA obtained from the experimental spectrum and the chemical literature  and (b) optimized spin matrix at $M=8$ and
$\Lambda=10^{-4}$. The spins are enumerated as in Fig.~\ref{fig:spin_matrix}. The chemical shifts on the diagonal are given in units of ppm, while the couplings $J_{ij}$ off the diagonal are given in units of Hz.
Cells are colored by the groups $F_1$--$F_4$ of the two coupled spins, split where they belong to different groups. Hatched cells mark the couplings absent from the GISSMO matrix: the 16 allylic couplings and two geminal couplings within the CH$_3$ group.}
    \label{fig:opt_spin}
\end{figure*}

\section{Details of the spin matrix construction and optimization procedure for NMR spectrum \label{app:NMR}}

\subsection{Details of the spin matrix \label{app:spin_mat}}

We number the carbon atoms of EPA from the carboxyl group (C1) to the terminal methyl group (C20) and denote
by H-$n$ the protons on carbon C$n$. For example, H-20 includes protons 1, 2 and 3 while  H-19 includes protons 4 and 5.     The 29 protons fall into four groups shown in Fig.~\ref{fig:EPA}. The $F_1$ group contains the
terminal CH$_3$ group and its neighboring CH$_2$ (H-20, H-19), while $F_2$ consists of the ten olefinic
protons belonging to the five double bonds. The $F_3$ group contains the eight protons of the four
bis-allylic CH$_2$ groups. Finally, the $F_4$ group consists of the remaining three CH$_2$ groups near the
carboxyl end of the molecule (H-4, H-3, H-2). Protons attached to the same carbon atom share a common
chemical shift, which gives 19 independent shifts $\nu_i$ in the Hamiltonian, Eq.~\eqref{eq:hnmr}.

The couplings can be divided into seven chemical types, defined by the bond path between the two protons
(Table~\ref{tab:couplings}). Three of them are vicinal $^3J$: the aliphatic coupling H--C--C--H within
$F_1$ and $F_4$~\cite{Pretsch2000,Alexandri2017}, the olefinic--allylic coupling =CH--CH$_2$ between each
olefinic proton and its neighboring CH$_2$~\cite{Pretsch2000,Sternhell1969}, and the cis-olefinic 
coupling H--C=C--H across each double bond~\cite{Pretsch2000,Alexandri2017}. Three are long-range: the
$^4J$ coupling between the two olefinic protons surrounding a bis-allylic CH$_2$,
=CH--CH$_2$--CH=~\cite{Pretsch2000}, the allylic coupling $^4J$, H--C=C--C--H, from an olefinic proton to the
CH$_2$ across its double bond~\cite{Pretsch2000,BarfieldChakrabarti1969}, and the homoallylic coupling
$^5J$, H--C--C=C--C--H, between consecutive bis-allylic CH$_2$ groups~\cite{Pretsch2000,BarfieldSternhell1972}.
Finally, the last type is the geminal coupling $^2J$, H--C--H, within each CH$_2$ and the
CH$_3$~\cite{Pretsch2000,Sternhell1969}.

Chemically equivalent couplings share one parameter. The 16 olefinic--allylic couplings between $F_2$ and
$F_3$ differ only in what lies beyond the CH$_2$, so a single parameter replaces the 16 independent GISSMO
values (split cells in Fig.~\ref{fig:spin_matrix}). Since all double bonds are cis, each olefinic proton
is trans to the CH$_2$ across its double bond, and the 16 allylic couplings between $F_2$ and
$F_3$ are of one kind as well. They are absent from GISSMO and enter as one additional parameter (hatched
cells in Fig.~\ref{fig:spin_matrix}). The remaining couplings are left independent: three aliphatic, two olefinic--allylic at the chain
ends (H-18/H-19 and H-4/H-5), five cis-olefinic, four $^4J$ across the bis-allylic CH$_2$ groups and
three homoallylic, which gives \emph{19 fitted couplings}. In our model, the protons on one carbon have the same
shift and the same couplings to all other protons, so the nine geminal couplings, one per CH$_2$ and CH$_3$
group, do not change the spectrum. We thus fix them at $-13$ Hz, for 28 couplings in total. Each fitted coupling
enters the penalty term of Eq.~\eqref{optim_glob} with the center $J_{ij}^{\mathrm{ini}}$ and width $\sigma_{ij}$ of its
type, centered within the literature values of Table~\ref{tab:couplings}. $J_{ij}^{\mathrm{ini}}$ is also the starting value of the fit. 

The initial chemical shifts are read from the experimental spectrum. Protons on the same carbon share one shift.
In group $F_1$, the shift of C$20$ is taken as the middle line of the triplet in window (1), and that of C$19$ as the middle line of the quintet in the lower-shift part of window (3). 
In group $F_2$, the ten olefinic protons form one unresolved multiplet, so they start at its centroid, with a Gaussian random perturbation
($\sigma=0.008$~ppm) to separate them. 
In group $F_3$, window (5) shows two lines for the four bis-allylic CH$_2$ groups. The spectrum does not tell which carbon gives which line, so we arbitrarily assign the lower line to C$16$ and C$7$ and the upper line to C$13$ and C$10$, each pair placed at $\pm 0.0015$~ppm
around its line.
In group $F_4$, the shift of C$3$ is taken as the middle of the quintet in window (2), that of C$2$ as the middle of the triplet in window (4), and that of C$4$ as the middle of the quartet in the higher-shift part of window (3).
The multiplet structure alone does not distinguish the two triplets (C$20$, C$2$) or the two quintets (C$19$, C$3$). We assign them from typical chemical shifts of fatty acids in CDCl$_3$, which Ref.~\cite{Alexandri2017} reports as $0.98$~ppm for the terminal CH$_3$ (C$20$),  $2.33$~ppm for the CH$_2$ next to the carboxyl group (C$2$), and $2.07$~ppm for the CH$_2$ between the terminal CH$_3$ and the first double bond (C$19$). The remaining quintet is then C$3$.
The initial and the optimized spin matrices are compared in Fig.~\ref{fig:opt_spin}.

Finally, let us make a comment about the units. The chemical shifts ($\nu_i$) and spin-spin couplings ($J_{ij}$) reported in NMR spectroscopy are conventionally expressed in ppm and Hz, respectively, as in Fig.~\ref{fig:opt_spin}.
Throughout this work, however, we use units in which $\hbar=1$ and the Hamiltonian coefficients in Eq.~\eqref{eq:hnmr}  are understood as angular frequencies. Accordingly, when constructing the Hamiltonian from experimental parameters, we convert the chemical shifts to Hz using the spectrometer frequency, $f=499.84\, \text{Hz/ppm}$, and multiply both the resulting shifts and the scalar couplings by $2\pi$. This ensures that the time evolution follows the convention adopted in the main text, without additional factors of $2\pi$.

\begin{table*}
\caption{Spin couplings $J_{ij}$ of EPA, expressed in Hz. H-$n$ denotes the proton(s) on carbon C$n$ shown in Fig.~\ref{fig:EPA}; the rows H-$n$, H-$n{\pm}1$ and H-$n$, H-$n{\pm}2$ stand for the 16 couplings of the olefinic protons to the adjacent bis-allylic CH$_2$ and the 16 to the one across the double bond, each set described by one parameter. The `Literature' column shows chemically plausible values from the literature,  the `GISSMO' column shows the published spin system~\cite{Dashti2017,Dashti2018}, and `Penalty' shows the center $J_{ij}^{\mathrm{ini}}$, as well as the $\sigma_{ij}$ of the penalty term of Eq.~\eqref{optim_glob}. Finally, the `Optimized' column shows the optimized values of couplings at $M=8$ and $\Lambda=10^{-4}$, with the statistical uncertainty $\delta J$ of the last digits in parentheses, estimated from the Gauss--Newton covariance at the optimum.}
\label{tab:couplings}
\begin{tabular}{@{}l@{\hspace{1em}}l l c c c@{}}
\hline\hline
\multicolumn{2}{l}{Coupling} & Literature & GISSMO & Penalty $J_{ij}^{\mathrm{ini}} \pm \sigma_{ij}$ & Optimized $J_{ij}$ \\
\hline
\multicolumn{6}{@{}l}{\emph{Vicinal $^3J$, aliphatic (H--C--C--H)}} \\
 & $^3J$(H-19, H-20) & $\approx 7$~\cite{Pretsch2000}, $6.9$--$7.5$~\cite{Alexandri2017} & $7.55$ & $7.0 \pm 1.0$ & $7.53(2)$ \\
 & $^3J$(H-3, H-4) &  & $6.8$--$7.6$ &  & $7.37(3)$ \\
 & $^3J$(H-2, H-3) &  & $5.3$--$10.0$ &  & $7.53(2)$ \\
\hline
\multicolumn{6}{@{}l}{\emph{Vicinal $^3J$, olefinic--allylic (=CH--CH$_2$)}} \\
 & $^3J$(H-18, H-19) & $6.2$--$6.8$~\cite{Pretsch2000}, $5$--$8$~\cite{Sternhell1969} & $7.47$ & $7.0 \pm 1.5$ & $8.67(7)$ \\
 & $^3J$(H-4, H-5) &  & $7.12$ &  & $7.00(6)$ \\
 & $^3J$(H-$n$, H-$n{\pm}1$), bis-allylic &  & $1.9$--$7.2$ &  & $7.01(3)$ \\
\hline
\multicolumn{6}{@{}l}{\emph{Vicinal $^3J$, cis-olefinic (H-C=C-H)}} \\
 & $^3J$(H-17, H-18) & $10.9$~\cite{Pretsch2000}, $\approx 10$~\cite{Alexandri2017} & $14.63$ & $10.8 \pm 1.0$ & $11.45(13)$ \\
 & $^3J$(H-14, H-15) &  & $14.92$ &  & $10.60(14)$ \\
 & $^3J$(H-11, H-12) &  & $14.96$ &  & $11.12(16)$ \\
 & $^3J$(H-8, H-9) &  & $12.84$ &  & $10.76(15)$ \\
 & $^3J$(H-5, H-6) &  & $13.06$ &  & $10.46(12)$ \\
\hline
\multicolumn{6}{@{}l}{\emph{$^4J$ across a bis-allylic CH$_2$ (=CH--CH$_2$--CH=)}} \\
 & $^4J$(H-15, H-17) & $\ll 1$~\cite{Pretsch2000} & $2.51$ & $0.5 \pm 1.0$ & $0.73(14)$ \\
 & $^4J$(H-12, H-14) &  & $1.26$ &  & $0.51(17)$ \\
 & $^4J$(H-9, H-11) &  & $0.30$ &  & $0.20(19)$ \\
 & $^4J$(H-6, H-8) &  & $1.45$ &  & $0.80(14)$ \\
\hline
\multicolumn{6}{@{}l}{\emph{Allylic $^4J$, trans (H--C=C--C--H)}} \\
 & $^4J$(H-$n$, H-$n{\pm}2$) & $-3.5$ to $+2.5$~\cite{Pretsch2000}, $-1.33$~\cite{BarfieldChakrabarti1969} & --- & $-1.5 \pm 1.0$ & $-1.56(4)$ \\
\hline
\multicolumn{6}{@{}l}{\emph{Homoallylic $^5J$ (H--C--C=C--C--H)}} \\
 & $^5J$(H-13, H-16) & $|J| \le 3$~\cite{Pretsch2000}, $+1.20$~\cite{BarfieldSternhell1972} & $1.46$ & $1.5 \pm 1.0$ & $2.02(11)$ \\
 & $^5J$(H-10, H-13) &  & $1.78$ &  & $1.44(11)$ \\
 & $^5J$(H-7, H-10) &  & $1.36$ &  & $1.35(11)$ \\
\hline
\multicolumn{6}{@{}l}{\emph{Geminal $^2J$ (H--C--H)}} \\
 & $^2J$(H-$n$, H-$n$) & $-8$ to $-18$~\cite{Pretsch2000}, $-12.5$~\cite{Sternhell1969} & $-22.5$ to $-4.7$ & --- & $-13.0$ (fixed) \\
\hline\hline
\end{tabular}
\end{table*}

\subsection{Operator basis\label{app:op_basis}}
Thanks to the secular approximation (see main text), the operator space can be divided into the so-called coherence sectors, labeled by the change of magnetization in each group.
An operator $O$ belongs to a sector labeled by $\mathbf{p}=(p_1,p_2,p_3,p_4)$ if
\begin{equation}
    [S^z_{F_k}, O]=p_k O,
    \qquad k=1,\ldots,4, \label{apcor}
\end{equation}
and $S_{F_k}^z = \sum_{i\in F_k} S_i^z$.
The integers $p_k$, referred to as coherence orders in NMR, specify the change of magnetization induced by $O$ in each group. For example, $S_i^+$ and $S_i^-$ have coherence orders $+1$ and $-1$, respectively, in the group containing spin $i$, while $S_i^z$ has coherence 0. 
Since $[H,S^z_{F_k}]=0$, the Jacobi identity applied to Eq.~\eqref{apcor} gives $[S^z_{F_k},[H,O]]=p_k[H,O]$. 
Consequently, coherence orders of the operator $[H,O]$ are the same as those of $O$. Therefore,  
time evolution preserves all four coherence orders
and operators belonging to different sectors evolve independently.

The correlation function in Eq.~\eqref{eq:fid} can be decomposed into contributions from positive and negative coherence sectors. Writing $A=(S_{\mathrm{tot}}^++S_{\mathrm{tot}}^-)/2$, where $S_{\mathrm{tot}}^\pm=\sum_i S_i^\pm$, and using the conservation of total magnetization, we obtain
\begin{equation}
    c(t)=\frac{1}{4}\left[
    \langle S_{\mathrm{tot}}^+(t)|S_{\mathrm{tot}}^+\rangle
    +\langle S_{\mathrm{tot}}^-(t)|S_{\mathrm{tot}}^-\rangle
    \right].
\end{equation}
The two contributions are complex conjugates of each other, so it is sufficient to calculate the positive-coherence correlation function $c_+(t)=\langle S_{\mathrm{tot}}^+(t)|S_{\mathrm{tot}}^+\rangle$, from which $c(t)=\frac{1}{2}\operatorname{Re}c_+(t)$.
Furthermore, since the secular approximation conserves the magnetization of each of the four groups separately, we can write $S_{\mathrm{tot}}^+=\sum_{k=1}^4 S_{F_k}^+$ and split the positive-coherence correlation function into four independent contributions, each associated with a distinct coherence sector. Each term $S_{F_k}^+=\sum_{i\in F_k}S_i^+$ has coherence order $+1$ in group $F_k$ and zero in the remaining groups, yielding
\begin{equation}
    c_+(t)=\sum_{k=1}^4
    \langle S_{F_k}^+(t)|S_{F_k}^+\rangle = \sum_{k=1}^4 c^{(k)}_+(t).
\end{equation}
Thus, the NMR signal can be obtained by considering the four coherence sector contributions separately.

The above construction motivates the choice of an operator basis suitable for this problem. We define four orthonormal bases, $\{A_i^{(k)}\}$, one for each relevant coherence sector, consisting of products of the local operators $\{\mathbbm{1},S^z,S^+,S^-\}$.
As in Eq.~\eqref{Ai}, we normalize the basis operators and restrict their spatial support to at most $M$ consecutive spins (based on the ordering defined in Fig.~\ref{fig:EPA}), but we do not impose translational invariance.
For the basis associated with fragment $F_k$, we retain only operators with coherence orders $p_k=+1$ and $p_{k'}=0$ for all $k'\neq k$. For example, this sector contains $S_i^+S_j^z$, where $i\in F_k$ and $j$ may belong to any fragment, as well as $S_i^+S_j^+S_l^-$, where $i\in F_k$ and $j,l$ belong to the same fragment. Conversely, operators such as $S_i^z$ or $S_i^+S_j^+$, with $i\in F_k$ and $j\notin F_k$, are excluded. 
Importantly, operators in a given coherence sector may act on spins belonging to different  groups, $F_1,\dots,F_4$, allowing the basis to capture the effects of interactions between fragments.

The full secular Hamiltonian is retained in this calculation, including the interactions between different fragments. Thus, the decomposition into coherence sectors reduces the computational cost without neglecting the influence of the remaining nuclear spins. This decomposition is exact for the secular Hamiltonian, while the restriction to operators supported on at most $M$ consecutive spins constitutes the only additional approximation.

\subsection{Optimization procedure\label{app:opt}}

Our model of the spin matrix contains $19$ independent shifts $\nu_i$ (protons attached to the same carbon atom are assigned a common chemical shift) and $28$ independent couplings $J_{ij}$, out of which the $9$ geminal $^2J$ couplings are fixed since they do not contribute to the simulated NMR spectrum.
Together with $6$ broadenings $\lambda_w$, this yields $44$ parameters to be fitted via nonlinear optimization. 
To carry out the optimization with respect to the experimental NMR spectrum, we first parametrize chemical shifts and scalar couplings by a real vector $\boldsymbol{\theta}$. Since the Hamiltonian depends linearly on these parameters, so does the Liouvillian $\mathcal{L}(\boldsymbol{\theta})=[H(\boldsymbol{\theta}),\cdot]$. Consequently, its matrix in the $F_k$ operator basis can be decomposed as
\begin{equation}
\mathcal{L}^{(k)}(\boldsymbol{\theta})
=\mathcal{L}^{(k)}_{0}+\sum_{p>0} \theta_p \mathcal{L}_p^{(k)},
\end{equation}
where the matrices $\mathcal{L}^{(k)}_p$ are independent of the parameters and can be precomputed. This allows the projected Liouvillian to be efficiently reconstructed at each optimization step without reevaluating its matrix elements.

To compute the correlation function, we can write it as
\begin{equation}
    c^{(k)}_+(t; \boldsymbol{\theta}) = \langle S^+_{F_k}(t)|S^+_{F_k}\rangle = \langle S^+_{F_k}| e^{- i t \mathcal{L}^{(k)}(\boldsymbol{\theta})}|S^+_{F_k}\rangle.
\end{equation}
It is possible to proceed as described in Sec.~\ref{corfun}, i.e., to diagonalize the Liouvillian matrix, $\mathcal{L}^{(k)}_{ij} =\langle A_i \mid \mathcal{L}^{(k)} A_j \rangle$, and  to use its eigenmodes. 

However, this part of the calculation can be sped up by exploiting the sparse structure of $\mathcal{L}^{(k)}_{ij}$ and using standard Lanczos propagation for calculating $e^{- i t \mathcal{L}^{(k)}}|S^+_{F_k}\rangle$.  The resulting correlation function is used to evaluate the spectral intensity defined in Eq.~\eqref{eq:intensity}.

It is convenient to represent both terms entering the cost function in Eq.~\eqref{optim_glob} as two vectors. 
\begin{equation}
    \mathcal{C}_{\boldsymbol{\lambda},\boldsymbol{\theta}}
    =
    \|\boldsymbol{C}\|^2,
    \qquad
    \boldsymbol{C}
    =
    \begin{pmatrix}
        \boldsymbol{C}_{\mathrm{fit}} \\
        \sqrt{\Lambda} \boldsymbol{C}_{\mathrm{penalty}} \label{ap_pen}
    \end{pmatrix}.
\end{equation}
Components of $\boldsymbol{C}_{\mathrm{fit}}$ are enumerated by the frequency windows, $w=1,\dots,6$, and experimental frequencies available in each window, $\omega_{w,l}$.
\begin{equation}
    \begin{aligned}
        (\boldsymbol{C}_{\mathrm{fit}})_{w,l}
        &=
        \frac{
            s_w I_{w,\lambda_w,\boldsymbol{\theta}}(\omega_{w,l})
            + b_w - I_{w,\mathrm{exp}}(\omega_{w,l})
        }{
            \sqrt{N_w}\,I_{w,\mathrm{exp}}^{\max}
        }. 
     \end{aligned}
\end{equation}     
Here, $N_w$ is the number of $\omega_{w,l}$ in window $w$, and $I_{w,\mathrm{exp}}^{\max} =\max_l I_{w,\mathrm{exp}}(\omega_{w,l})$. The scale $s_w$ and baseline $b_w$ take their least-squares optimal values for each choice of $\boldsymbol{\theta}$ and $\boldsymbol{\lambda}$,
see Eq.~\eqref{cost1}. Components of $\boldsymbol{C}_{\mathrm{penalty}}$ are enumerated by the {\it independently} fitted elements of the spin matrix.
\begin{equation}
    \begin{aligned}
        (\boldsymbol{C}_{\mathrm{penalty}})_{i,j}
        &=
        \frac{J_{ij} - J_{ij}^{\mathrm{ini}}}{\sigma_{ij}}. 
    \end{aligned}
\end{equation}
We minimize $\|\boldsymbol{C}\|^2$ using the Levenberg--Marquardt
algorithm~\cite{Levenberg1944,Marquardt1963}.

\begin{figure}[htbp]
    \centering
    \includegraphics[width=1.0\linewidth]{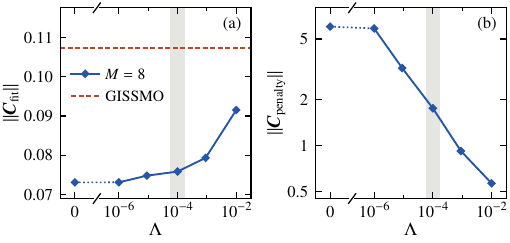}
    \caption{Dependence of the norms (a) $\lVert C_{\rm fit} \lVert$ and (b) $\lVert C_{\rm penalty}\lVert$ on the 
    penalty strength  $\Lambda$ of Eq.~\eqref{optim_glob}. Results are obtained for $M=8$,
    and the dashed line represents the result of the GISSMO method. 
    The shaded column marks $\Lambda=10^{-4}$, used for
    Fig.~\ref{fig:new_spectrum} and Table~\ref{tab:couplings}.}
    \label{fig:priors}
\end{figure}

Finally, we analyze the dependence of the fit on the penalty
strength $\Lambda$, introduced in Eqs.~\eqref{optim_glob} and \eqref{ap_pen}. 
 Fig.~\ref{fig:priors} shows this dependence for $M=8$. Increasing $\Lambda$ reduces the deviation of the couplings from their literature values, as captured by $ \|\boldsymbol{C}_{\mathrm{penalty}}\|^2$. It happens at the expense of agreement with the experimental spectrum, quantified by $ \|\boldsymbol{C}_{\mathrm{fit}}\|^2$. The choice $\Lambda=10^{-4}$ retains a reasonably small error of spectrum reconstruction while suppressing deviations from the chemically expected couplings. This value is used for Fig.~\ref{fig:new_spectrum} and Table~\ref{tab:couplings}.

\bibliography{bib}

\end{document}